\documentclass[sigconf,nonacm,balance=false]{acmart}

\usepackage{amsmath,amsthm}
\usepackage{booktabs,multirow,colortbl,xcolor,tabularx,array}
\usepackage{graphicx}
\usepackage{adjustbox}
\usepackage{placeins}
\usepackage{stfloats} 
\usepackage{algorithm}
\usepackage{algpseudocode}

\setcopyright{none}
\definecolor{larsStdRed}{HTML}{C72B36}
\definecolor{larsGainBlue}{HTML}{E8F1FF}

\begin{document}

\title{Shared Sparse Semantic IDs for Autoregressive and Parallel Generative Recommendation}

\author{Fengshi Zhang}
\affiliation{%
  \institution{East China Normal University}
  \city{Shanghai}
  \country{China}
}

\author{Cong Xu}
\authornote{Cong Xu and Wei Zhang are co-corresponding authors.}
\affiliation{%
  \institution{Anhui Normal University}
  \city{Wuhu}
  \country{China}
}

\author{Xiyan Ding}
\affiliation{%
  \institution{East China Normal University}
  \city{Shanghai}
  \country{China}
}

\author{Wei Zhang}
\makeatletter
\@ifclasslater{acmart}{2026/08/29}{\authornotemark[2]}{\authornotemark[1]}
\makeatother
\affiliation{%
  \institution{East China Normal University}
  \city{Shanghai}
  \country{China}
}
\renewcommand{\shortauthors}{Zhang et al.}

\begin{abstract}
Semantic IDs (SIDs) allow generative recommenders to share information across items. With only a few tokens per item, each token should capture information that the others miss. Residual quantization can assign multiple tokens to similar attributes, while separate codebooks at successive levels limit token reuse across positions.

We propose \textbf{LARS--NTB}, a framework that separates token selection from token ordering. Our tokenizer, LARS, represents each item embedding as a sparse linear combination of vectors from a shared codebook. It jointly estimates their coefficients using the Lasso, which tends to select one of several highly correlated vectors. This can leave room for complementary attributes. Because all positions share one codebook, each token denotes the same vector wherever it appears. Reordering the selected vectors together with their coefficients preserves the reconstruction but changes which items share a prefix. We exploit this flexibility in Near-Tie Branch Balancing (NTB), which reorders tokens to reduce the concentration of frequent items under a few prefixes.

Across three datasets, LARS--NTB improves NDCG@10 by 5.08\% to 7.91\% over the strongest external baselines in autoregressive recommendation and achieves the highest mean NDCG@10 on each dataset in parallel recommendation. On Beauty, later tokens capture additional attributes, and a category mapping learned at the first position transfers to later positions. Code: \href{https://github.com/zhangfengshi61-del/data/tree/main/data/LARS-NTB-paper-code-server-20261207}{GitHub}.
\end{abstract}


\maketitle

\newskip\savedabove\savedabove=\abovedisplayskip
\newskip\savedbelow\savedbelow=\belowdisplayskip
\newskip\savedshortabove\savedshortabove=\abovedisplayshortskip
\newskip\savedshortbelow\savedshortbelow=\belowdisplayshortskip
\setlength{\abovedisplayskip}{5pt plus 1pt minus 2pt}
\setlength{\belowdisplayskip}{5pt plus 1pt minus 2pt}
\setlength{\abovedisplayshortskip}{2pt plus 1pt}
\setlength{\belowdisplayshortskip}{3pt plus 1pt minus 1pt}
\section{Introduction}\label{sec:intro}
Generative recommender systems retrieve items by generating their identifiers given a user's interaction history~\cite{hou2025rpg,rajput2023tiger}. A semantic ID (SID) represents an item as a sequence of discrete tokens. Related items can share tokens, allowing a model to generalize from interactions with one item to others. Recent work has improved item tokenization by incorporating collaborative signals, regularizing code assignments, and optimizing tokenizers for recommendation~\cite{fu2026diger,liu2025etegrec,wang2024letter}.

Longer SIDs can encode more information about an item, but they also increase generation costs. In autoregressive recommendation, each additional token requires another decoding step~\cite{hou2025rpg,liu2026scaling}. \textbf{Given a limited token budget, how can we construct SIDs that capture complementary attributes and support token reuse across positions?}

Residual quantization (RQ) is widely used to construct SIDs~\cite{rajput2023tiger,wang2024letter}. At each level, RQ selects a codeword from a separate codebook to approximate the residual left by earlier levels. The selected indices form the SID in level order. This design has two limitations that affect how tokens represent attributes within an item and how items share them.

\begin{figure}[t]
\centering
\includegraphics[width=.94\columnwidth]{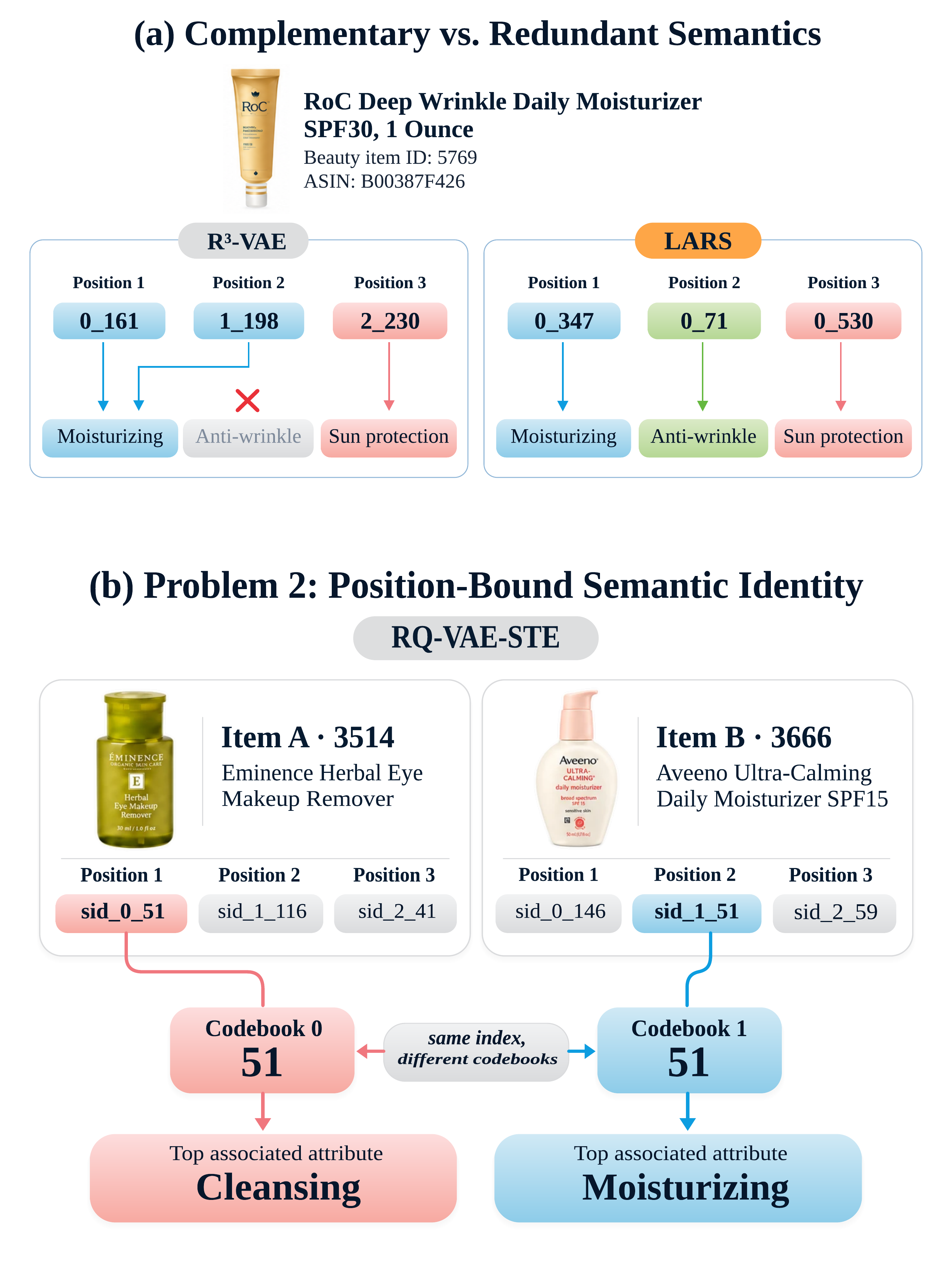}
\caption{Two limitations of using a separate codebook at each level. (a) Tokens can repeat the same attribute. (b) The same index can denote different codewords across positions. Attribute associations are illustrative.}
\Description{Panel (a) compares redundant and complementary attributes on a Beauty item. Panel (b) shows that index 51 in two RQ-VAE codebooks has different associated attributes.}
\label{fig:motivation}
\end{figure}

\noindent\textbf{(1) Intra-item semantic redundancy.} Each residual update accounts for what earlier codewords have already explained. Yet a codeword can further reduce reconstruction error by refining the representation of an attribute that earlier tokens already capture. For example, a skin care product may both moisturize the skin and reduce wrinkles. As Figure~\ref{fig:motivation}(a) illustrates, several tokens may describe the moisturizing effect, leaving little room to encode wrinkle reduction.

\noindent\textbf{(2) Limited cross-position semantic reuse.} The same semantic attribute may be encoded at different token positions in the SIDs of different items. However, with a separate codebook at each level, a token's identity depends on both its index and its position. Even identical indices can refer to different codewords (Figure~\ref{fig:motivation}(b)). This limits opportunities for items with few interactions to share tokens with popular items that have the same attribute.

To address these limitations, we propose \textbf{LARS--NTB}, a framework that separates token selection from token ordering. Our tokenizer, \textbf{LARS}, builds a single dictionary of vectors, called \emph{atoms}, from item embeddings~\cite{palumbo2025text2tracks}. It represents each embedding as a sparse linear combination of atoms and jointly estimates their coefficients using the Lasso~\cite{tibshirani1996lasso}. The SID retains the indices of up to three active atoms with the largest coefficient magnitudes.

Joint estimation lets us assess what each atom contributes given the others. When two atoms are highly correlated, the Lasso may assign a zero coefficient to one if the other already explains most of their shared information~\cite{zou2005elastic}. When this overlap reflects a common attribute, suppressing the redundant atom can leave room for a complementary one. Appendix~\ref{app:theory} analyzes when this occurs. The shared dictionary also lets different items use the same token for an atom regardless of its position.

These choices give us the freedom to order tokens after selection. No selected atom is tied to a particular quantization level. Since the reconstruction is a weighted sum, permuting the retained atoms together with their coefficients preserves both the selected set and its reconstruction (Proposition~1).

Token order still determines which items share a prefix. Sorting by coefficient magnitude can group many frequent items under a few prefixes, leaving an autoregressive model to distinguish them with the remaining tokens. We introduce \textbf{Near-Tie Branch Balancing (NTB)} to distribute this load more evenly. NTB keeps the first token fixed and swaps the last two only when their coefficient magnitudes are close and the swap reduces the concentration of prefix loads.

Do the benefits of joint token selection extend to models that predict all tokens in parallel? Parallel prediction removes sequential decoding, although token order still determines the target assigned to each prediction head. We examine this question on Beauty, Toys, and MicroLens50K using the autoregressive recommender TIGER~\cite{rajput2023tiger} and a version of RPG~\cite{hou2025rpg} adapted to predict three tokens in parallel.

Our main contributions are as follows.

\begin{itemize}\setlength{\itemsep}{1pt}\setlength{\parsep}{0pt}
\item \textbf{Joint sparse semantic encoding.} LARS jointly selects atoms from a shared dictionary to reduce redundancy within items and enable token reuse across positions.
\item \textbf{Support-preserving token ordering.} We show why token order can change without affecting the reconstruction and use this property to balance prefix loads with NTB.
\item \textbf{Semantic analysis and evaluation across generation paradigms.} We measure the additional attributes captured by later tokens, test whether category mappings transfer across positions, and evaluate recommendation accuracy under both generation settings, including for items with few interactions.
\end{itemize}

\section{Related Work}

\noindent\textbf{Item Tokenization.} Vector quantization is a predominant approach to constructing SIDs for generative recommendation. Residual quantization builds hierarchical codes through successive approximation \cite{rajput2023tiger}, whereas product quantization decomposes item representations into independently encoded subspaces \cite{jegou2011pq,ge2013opq,hou2025rpg}. Prior work has improved identifier quality through semantic and collaborative alignment \cite{zhu2024cost,wang2024letter}, advances in quantization \cite{wan2026r3vae}, and joint optimization of item tokenization and recommendation \cite{liu2025etegrec,fu2026diger}. Recent studies further investigate the geometry of representations before quantization \cite{he2026geosid} and information carryover across residual quantization stages \cite{luo2026prq}. These studies improve the information used for tokenization and the quality of quantization. LARS focuses on how a fixed budget of tokens can represent an item through joint selection from an shared dictionary built offline.

\noindent\textbf{Sparse Coding.} Sparse coding represents an input as a linear combination of a small number of dictionary atoms, with Lasso jointly estimating atom coefficients through sparse regularization \cite{tibshirani1996lasso}. Recent studies have applied sparse representations to generative retrieval and recommendation, including music identifiers learned from a dictionary \cite{palumbo2025text2tracks} and item identifiers derived from pretrained sparse autoencoders \cite{luo2026api}. These approaches construct discrete representations from signed atom indices and feature activation information, respectively. LARS uses a fixed shared dictionary and retains the dominant atom indices after joint sparse coding. We then optimize the order of these indices separately.

\noindent\textbf{SID Structure and Generation.} The structure of an SID affects how a generator predicts its tokens. Prior work explores adaptive hierarchies \cite{hadad2026ast} and uses latent tokens to guide generation along multiple paths \cite{hou2026latte}. Other approaches represent items as unordered sets \cite{lin2025setrec} or predict tokens in parallel \cite{hou2025rpg}. NTB preserves the first token and the set of selected atoms while adjusting the order of the remaining tokens. Both generators can use the resulting sequences without increasing the token budget.

\section{Preliminaries}\label{sec:prelim}

\textbf{Task Formulation.} Let \(\mathcal U\) and \(\mathcal I\) denote the user and item sets. Given a user's interaction history \(h_u^t=(i_1,\ldots,i_t)\), the goal is to predict the next item \(i_{t+1}\). Each item \(i\) has a content embedding \(x_i\in\mathbb R^d\), with normalized representation \(\bar x_i=x_i/\|x_i\|_2\). An item tokenizer maps \(i\) to an SID \(s_i=(s_{i,1},\ldots,s_{i,m_i})\), where \(m_i\le B\) and \(B=3\) for our tokenizer. We distinguish \(s_i\) from the complete identifier \(q_i^g\) used by a recommendation paradigm \(g\), which may include padding tokens (PAD), a suffix to distinguish items with identical SIDs, or other special tokens required by its protocol. These additional tokens do not increase the semantic budget. Let \(\mathcal D_{\mathrm{tr}}\) denote the set of training pairs $(h,i)$, each comprising a history and its target item. For NTB, \(n_i\) counts target occurrences of item \(i\) from the second interaction onward in each user\textquotesingle s full training sequence, excluding validation and test.

\textbf{Autoregressive and Parallel Recommendation.} We consider autoregressive (AR) and parallel (PAR) semantic ID prediction. Let \(\mathcal J_i^g\) denote the target positions included in the training loss under paradigm \(g\). An autoregressive recommender predicts each target token conditioned on the history and the preceding identifier tokens:
\[
F_{\theta_{\mathrm{AR}}}^{\mathrm{AR}}(i,h)
=\sum_{\ell\in\mathcal J_i^{\mathrm{AR}}}
\log p_{\theta_{\mathrm{AR}}}
(q_{i,\ell}^{\mathrm{AR}}\mid h,q_{i,<\ell}^{\mathrm{AR}}).
\]
Parallel recommenders such as RPG \cite{hou2025rpg} predict all target tokens directly from the history:
\[
F_{\theta_{\mathrm{PAR}}}^{\mathrm{PAR}}(i,h)
=\sum_{\ell\in\mathcal J_i^{\mathrm{PAR}}}
\log p_{\theta_{\mathrm{PAR}}}^{(\ell)}
(q_{i,\ell}^{\mathrm{PAR}}\mid h).
\]
Here, \(p^{(\ell)}\) denotes the predictive distribution at position \(\ell\). For both paradigms, the training objective is the sum of negative log probabilities over target tokens:
\[
\mathcal L_{\mathrm{rec}}^g(\theta_g)
=-\sum_{(h,i)\in\mathcal D_{\mathrm{tr}}}
F_{\theta_g}^{g}(i,h).
\]
At inference, each generator retrieves candidates and maps their predicted tokens to catalog items. We evaluate the resulting item rankings.

\textbf{Selected atoms and token order.} Let \(D=[d_1,\ldots,d_K]\in\mathbb R^{d\times K}\) be a shared dictionary of atoms with unit norm, and let \(\alpha_i\in\mathbb R^K\) be the coefficient vector of item \(i\). We call the set of selected atom indices the \emph{support} and denote it by \(S_i\subseteq\{1,\ldots,K\}\), with \(|S_i|=m_i\le B\). The selected atoms yield the weighted representation \(\hat x_i=\sum_{k\in S_i}\alpha_{i,k}d_k.\)
The set \(S_i\) specifies which atoms represent an item, and \(s_i\) specifies their order for generation. Coefficients are used during offline encoding; the generator receives the ordered indices. This distinction motivates the two stages of LARS--NTB.

\section{Method}\label{sec:method}

\subsection{Overall Framework}

\begin{figure*}[t]
\centering
\includegraphics[width=.93\textwidth]{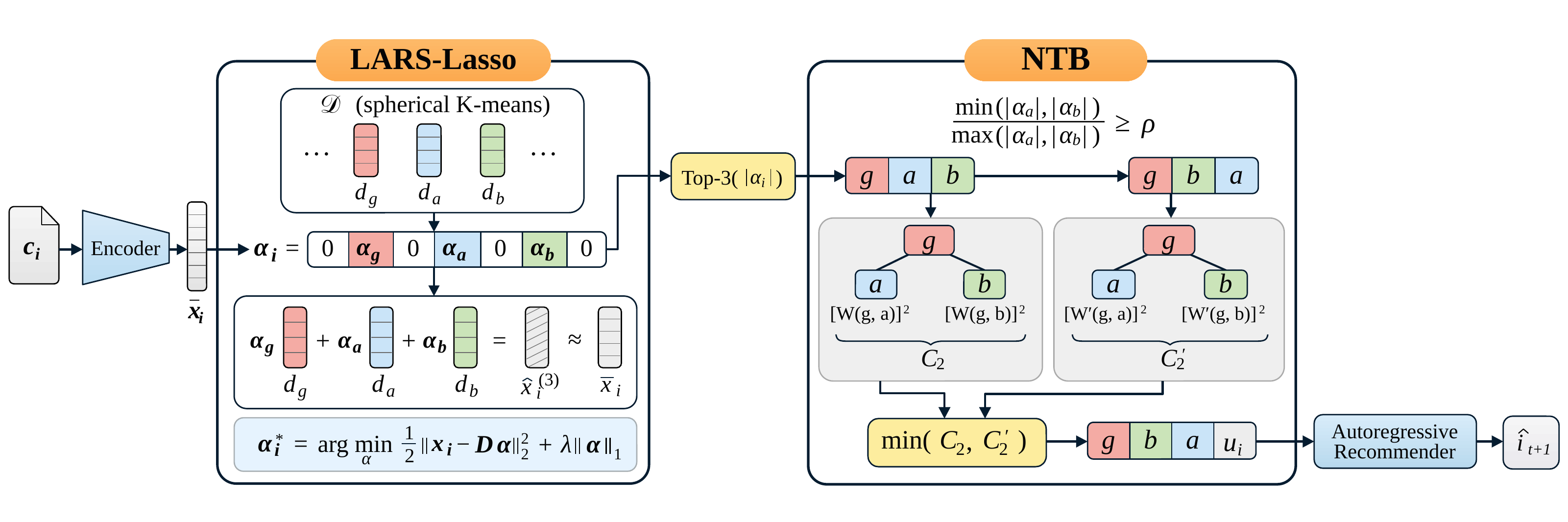}
\caption{LARS--NTB with an autoregressive recommender. LARS selects up to three atoms. NTB considers swaps between tokens with similar coefficient magnitudes and accepts a swap only if it lowers $C_2$. Only two branches change. Here $c_i$ denotes item content. Lasso uses a normalized embedding. TIGER appends the suffix $u_i$ for disambiguation. RPG omits it.}
\Description{Schematic of item content encoding, a shared dictionary, joint Lasso atom selection, semantic ID construction, near-tie branch balancing, and an autoregressive recommender.}
\label{fig:framework}
\end{figure*}

LARS--NTB constructs SIDs in two offline stages (Figure~\ref{fig:framework}). LARS determines the semantic atoms that represent each item. NTB then arranges those atoms to improve the distribution of autoregressive prefixes. The resulting IDs provide semantic targets for both autoregressive and parallel generators.

\subsection{Sparse Coding with a Shared Dictionary}

\textbf{Shared dictionary.} Following Section~\ref{sec:prelim}, we normalize each content embedding to \(\bar{x}_i\in\mathbb{R}^{d}\) and apply spherical \(K\)-means \cite{dhillon2001spherical} to the available item content embeddings to construct a single dictionary:
\[
D=[d_1,\ldots,d_K]\in\mathbb{R}^{d\times K},
\qquad \|d_k\|_2=1.
\]
Each index $k$ identifies the same atom $d_k$ across all items and positions. We fit the dictionary using item content alone. For example, a feature that dominates one item's embedding may contribute less to another. Its atom can appear first in one SID and third in the other. In both cases, the generator receives the same token index for this feature.

\textbf{Joint sparse coefficient estimation.} With $D$ fixed, we use Lasso \cite{tibshirani1996lasso} to estimate all $K$ coefficients jointly and account for their combined contributions:
\[
\alpha_i^{\star}\in\arg\min_{\alpha\in\mathbb{R}^{K}}
\left\{
\frac{1}{2}\|\bar{x}_i-D\alpha\|_2^2
+\lambda\|\alpha\|_1
\right\},
\]
where \(\lambda>0\) balances reconstruction fidelity and sparsity. Expanding the reconstruction term gives
\[
\begin{aligned}
\frac12\|\bar{x}_i-D\alpha\|_2^2
&=\frac12\|\bar{x}_i\|_2^2
-\alpha^{\top}D^{\top}\bar{x}_i\\
&\quad+\frac12\alpha^{\top}D^{\top}D\alpha.
\end{aligned}
\]
Writing $G=D^\top D$, the quadratic term contains interactions among atoms:
\[
\frac12\alpha^\top G\alpha
=\frac12\sum_{k=1}^{K}\alpha_k^2+
\sum_{j<k}\alpha_j\alpha_k d_j^\top d_k,
\]
where $\|d_k\|_2=1$. The inner products $d_j^\top d_k$ couple the coefficients of atoms that explain similar components of the embedding. Appendix~\ref{app:theory} analyzes two competing atoms with unequal, nonnegative least squares coefficients. Under a sufficiently tight $\ell_1$ constraint, the smaller coefficient falls to zero. If both atoms remain active with coefficients of the same sign, merging them incurs a smaller increase in the Lasso objective as their cosine similarity increases, holding the transferred coefficient fixed. Similarity alone does not force one atom to disappear. In the symmetric case analyzed in Appendix~\ref{app:theory}, both coefficients remain active for any positive budget in the stated range. These results concern the sparse representation before truncation. We test whether the selected tokens capture complementary attributes in Section~\ref{sec:representation_eval}.

\textbf{Numerical solver.} We use the Lasso variant of least angle regression (Lasso--LARS) \cite{efron2004least} to trace the solution path to the chosen $\lambda$. We refer to the tokenizer as LARS and its solver as Lasso--LARS. The tokenizer ranks atoms by their final coefficient magnitudes, regardless of when they enter the active set. All three solvers in Appendix~\ref{app:structural} produce identical SIDs on the evaluated catalogs.

\subsection{Atom Selection and Token Ordering}

\textbf{Selecting atoms.} To obtain a compact SID from the sparse solution, we set the budget to \(B=3\) and retain at most \(B\) indices with the largest coefficient magnitudes among those exceeding an activity threshold \(\varepsilon>0\):
\[
S_i=\operatorname{Top}_{B}
\left\{k:|\alpha_{i,k}^{\star}|>\varepsilon\right\},
\quad m_i=|S_i|\leq B.
\]
The two parameters serve different purposes. The regularization strength $\lambda$ controls sparsity during reconstruction, whereas $B$ limits the number of indices passed to the generator. If more than $B$ coefficients exceed the threshold, truncation can change the reconstruction. The invariance result below applies to the retained terms.

The initial SID $s_i^{(0)}=(k_{i,1},\ldots,k_{i,m_i})$ lists atoms in decreasing order of coefficient magnitude, breaking ties by index. Shorter sequences are padded according to the generator's protocol. The generator receives only the indices, so two items can have different coefficient vectors yet share an SID. In particular, ranking by magnitude discards the sign. On Beauty, a small number of negative coefficients survive the activity threshold at $\varepsilon=10^{-8}$, but none survive Top-3 selection (Table~\ref{tab:sign_audit}).

\textbf{Token sharing across items.} For atom \(k\), define its exposure in training targets as \(N_k=\sum_{i\in\mathcal I}n_i\mathbf{1}[k\in S_i].\)
An item with few interactions can share an atom with frequently observed items. A large $N_k$ indicates many training examples for that token. For models with separate prediction heads, the number of examples available to each head also depends on the token's position.

\textbf{Reordering tokens.} All selected atoms belong to the same dictionary. For any permutation $\pi$ of $\{1,\ldots,m_i\}$,
\[
\begin{aligned}
\hat{x}_i
&=\sum_{j=1}^{m_i}\alpha_{i,k_{i,j}}^{\star}d_{k_{i,j}}\\
&=\sum_{j=1}^{m_i}\alpha_{i,k_{i,\pi(j)}}^{\star}d_{k_{i,\pi(j)}}.
\end{aligned}
\]
\textbf{Proposition 1 (Invariance under permutation).} Any permutation of the selected atom--coefficient pairs preserves the selected support and its weighted linear reconstruction in the preceding equation.

Appendix~\ref{app:perm} gives the proof. The reconstruction is invariant to order, but a generator can assign different scores to different permutations. This distinction allows us to optimize token order after selecting the atoms.

\subsection{Near-Tie Branch Balancing}

\textbf{When can tokens swap?} For an SID $s_i=(g,a,b)$, NTB keeps the first token $g$ (the root) fixed. The swap $(g,a,b)\rightarrow(g,b,a)$ is eligible when the magnitudes of the last two coefficients are close:
\[
 r_i=\frac{\min\{|\alpha_{i,a}^{\star}|,|\alpha_{i,b}^{\star}|\}}
 {\max\{|\alpha_{i,a}^{\star}|,|\alpha_{i,b}^{\star}|\}}
 \geq\rho,\quad 0<\rho\leq1.
\]
Fixing the root preserves the dominant atom and the partition at the first level. The threshold controls how far the resulting order can depart from the initial magnitude order. SIDs with fewer than three atoms retain their original order.

\textbf{Balancing prefix loads.} We assign each item a weight $w_i=1+n_i$, where $n_i$ counts training targets as defined in Section~\ref{sec:prelim}. For a collection of ordered SIDs $s$, the load of prefix $(g,t)$ sums the weights of items whose first two tokens are $g$ and $t$. We exclude prefixes ending in PAD.
\[
 W_s(g,t)=\sum_{i:\,s_{i,2}\ne\mathrm{PAD}}w_i
 \mathbf{1}[(s_{i,1},s_{i,2})=(g,t)].
\]
We use admissible local swaps to minimize the sum of squared loads \(C_2(s)=\sum_{g,t}W_s(g,t)^2.\)
The unit offset represents each catalog item, and $n_i$ accounts for its exposure during training. The squared objective places a larger penalty on heavily loaded branches and measures weighted overlap between items sharing a prefix (Appendix~\ref{app:convergence}).

For a candidate swap moving an item of weight \(w_i\) from \((g,a)\) to \((g,b)\), let \(W_a=W_s(g,a)\) and \(W_b=W_s(g,b)\) be the current loads. The exact change is
\[
\begin{aligned}
\Delta C_2
&=(W_a-w_i)^2+(W_b+w_i)^2-W_a^2-W_b^2\\
&=2w_i(W_b+w_i-W_a).
\end{aligned}
\]
Equivalently, a swap helps precisely when $W_a-W_b>w_i$. This condition explains why moving an item to a lighter branch can still be counterproductive. If the gap is smaller than the item's weight, the move reverses the imbalance and increases its magnitude. At equality the two loads simply trade places.

NTB accepts eligible swaps with $\Delta C_2<0$ and immediately updates the affected loads. Algorithm~\ref{alg:ntb} terminates after a pass without accepted swaps or at the pass limit $P$. Strict descent prevents cycles, and a pass with no accepted swaps yields a local optimum over eligible swaps for any one item (Appendix~\ref{app:convergence}).

\begin{table*}[!t]
\centering
\caption{Autoregressive recommendation comparison (TIGER, \%). Values are mean$^{(\mathrm{SD})}$. Bold indicates the highest displayed mean. External gains use the displayed means; gains over LARS use the means at full precision in Table~\ref{tab:full_tiger}.}
\label{tab:main}
\begingroup
\fontsize{7.2}{8.5}\selectfont
\setlength{\tabcolsep}{1.55pt}
\renewcommand{\arraystretch}{0.98}
\begin{tabularx}{\textwidth}{@{}l*{4}{>{\centering\arraybackslash}X}@{\hspace{2.6pt}}*{4}{>{\centering\arraybackslash}X}@{\hspace{2.6pt}}*{4}{>{\centering\arraybackslash}X}@{}}
\toprule
\multirow{2}{*}{\textbf{Method}} & \multicolumn{4}{c}{\textbf{Beauty}} & \multicolumn{4}{c}{\textbf{Toys}} & \multicolumn{4}{c}{\textbf{MicroLens50K}} \\
\cmidrule(lr){2-5}\cmidrule(lr){6-9}\cmidrule(l){10-13}
 & \textbf{HR@5} & \textbf{HR@10} & \textbf{NDCG@5} & \textbf{NDCG@10} & \textbf{HR@5} & \textbf{HR@10} & \textbf{NDCG@5} & \textbf{NDCG@10} & \textbf{HR@5} & \textbf{HR@10} & \textbf{NDCG@5} & \textbf{NDCG@10} \\
\midrule
\multicolumn{13}{@{}l}{\itshape Generative recommendation methods} \\
ETEGRec & $3.88^{\scriptscriptstyle (0.10)}$ & $6.01^{\scriptscriptstyle (0.16)}$ & $2.57^{\scriptscriptstyle (0.06)}$ & $3.25^{\scriptscriptstyle (0.09)}$ & $3.38^{\scriptscriptstyle (0.11)}$ & $5.07^{\scriptscriptstyle (0.14)}$ & $2.29^{\scriptscriptstyle (0.09)}$ & $2.84^{\scriptscriptstyle (0.07)}$ & $2.97^{\scriptscriptstyle (0.14)}$ & $4.61^{\scriptscriptstyle (0.21)}$ & $1.90^{\scriptscriptstyle (0.09)}$ & $2.43^{\scriptscriptstyle (0.13)}$ \\
LETTER & $4.39^{\scriptscriptstyle (0.11)}$ & $6.74^{\scriptscriptstyle (0.19)}$ & $2.86^{\scriptscriptstyle (0.06)}$ & $3.61^{\scriptscriptstyle (0.08)}$ & $3.88^{\scriptscriptstyle (0.12)}$ & $6.09^{\scriptscriptstyle (0.13)}$ & $2.57^{\scriptscriptstyle (0.07)}$ & $3.28^{\scriptscriptstyle (0.09)}$ & $2.91^{\scriptscriptstyle (0.11)}$ & $4.39^{\scriptscriptstyle (0.17)}$ & $1.89^{\scriptscriptstyle (0.08)}$ & $2.35^{\scriptscriptstyle (0.10)}$ \\
DIGER & $4.37^{\scriptscriptstyle (0.23)}$ & $6.64^{\scriptscriptstyle (0.30)}$ & $2.92^{\scriptscriptstyle (0.13)}$ & $3.65^{\scriptscriptstyle (0.22)}$ & $3.88^{\scriptscriptstyle (0.23)}$ & $5.87^{\scriptscriptstyle (0.32)}$ & $2.62^{\scriptscriptstyle (0.20)}$ & $3.26^{\scriptscriptstyle (0.19)}$ & $2.86^{\scriptscriptstyle (0.15)}$ & $4.34^{\scriptscriptstyle (0.19)}$ & $1.84^{\scriptscriptstyle (0.10)}$ & $2.31^{\scriptscriptstyle (0.10)}$ \\
R3-VAE & $4.72^{\scriptscriptstyle (0.12)}$ & $7.10^{\scriptscriptstyle (0.18)}$ & $3.13^{\scriptscriptstyle (0.07)}$ & $3.89^{\scriptscriptstyle (0.11)}$ & $4.47^{\scriptscriptstyle (0.14)}$ & $6.61^{\scriptscriptstyle (0.23)}$ & $3.06^{\scriptscriptstyle (0.11)}$ & $3.74^{\scriptscriptstyle (0.14)}$ & $3.02^{\scriptscriptstyle (0.15)}$ & $4.54^{\scriptscriptstyle (0.22)}$ & $1.96^{\scriptscriptstyle (0.09)}$ & $2.45^{\scriptscriptstyle (0.11)}$ \\
\midrule
\multicolumn{13}{@{}l}{\itshape Quantization methods for semantic IDs} \\
PQ-KMeans & $4.48^{\scriptscriptstyle (0.16)}$ & $6.88^{\scriptscriptstyle (0.20)}$ & $2.99^{\scriptscriptstyle (0.12)}$ & $3.76^{\scriptscriptstyle (0.14)}$ & $4.36^{\scriptscriptstyle (0.16)}$ & $6.68^{\scriptscriptstyle (0.27)}$ & $2.90^{\scriptscriptstyle (0.13)}$ & $3.65^{\scriptscriptstyle (0.16)}$ & $2.66^{\scriptscriptstyle (0.20)}$ & $4.09^{\scriptscriptstyle (0.26)}$ & $1.70^{\scriptscriptstyle (0.14)}$ & $2.16^{\scriptscriptstyle (0.15)}$ \\
RQ-KMeans & $4.48^{\scriptscriptstyle (0.20)}$ & $6.83^{\scriptscriptstyle (0.31)}$ & $2.98^{\scriptscriptstyle (0.15)}$ & $3.74^{\scriptscriptstyle (0.17)}$ & $3.94^{\scriptscriptstyle (0.19)}$ & $6.09^{\scriptscriptstyle (0.32)}$ & $2.65^{\scriptscriptstyle (0.11)}$ & $3.35^{\scriptscriptstyle (0.14)}$ & $2.38^{\scriptscriptstyle (0.18)}$ & $3.72^{\scriptscriptstyle (0.28)}$ & $1.50^{\scriptscriptstyle (0.12)}$ & $1.93^{\scriptscriptstyle (0.13)}$ \\
PQ-VAE & $4.51^{\scriptscriptstyle (0.16)}$ & $6.84^{\scriptscriptstyle (0.21)}$ & $3.02^{\scriptscriptstyle (0.08)}$ & $3.77^{\scriptscriptstyle (0.14)}$ & $4.23^{\scriptscriptstyle (0.11)}$ & $6.39^{\scriptscriptstyle (0.22)}$ & $2.85^{\scriptscriptstyle (0.09)}$ & $3.54^{\scriptscriptstyle (0.12)}$ & $2.16^{\scriptscriptstyle (0.17)}$ & $3.38^{\scriptscriptstyle (0.21)}$ & $1.38^{\scriptscriptstyle (0.10)}$ & $1.78^{\scriptscriptstyle (0.12)}$ \\
RQ-VAE (STE) & $4.42^{\scriptscriptstyle (0.10)}$ & $6.68^{\scriptscriptstyle (0.16)}$ & $2.98^{\scriptscriptstyle (0.07)}$ & $3.71^{\scriptscriptstyle (0.10)}$ & $4.05^{\scriptscriptstyle (0.16)}$ & $6.11^{\scriptscriptstyle (0.26)}$ & $2.74^{\scriptscriptstyle (0.10)}$ & $3.40^{\scriptscriptstyle (0.15)}$ & $2.52^{\scriptscriptstyle (0.11)}$ & $3.93^{\scriptscriptstyle (0.19)}$ & $1.60^{\scriptscriptstyle (0.09)}$ & $2.06^{\scriptscriptstyle (0.11)}$ \\
RQ-VAE (Gumbel) & $2.21^{\scriptscriptstyle (0.21)}$ & $3.40^{\scriptscriptstyle (0.25)}$ & $1.46^{\scriptscriptstyle (0.19)}$ & $1.85^{\scriptscriptstyle (0.24)}$ & $0.62^{\scriptscriptstyle (0.10)}$ & $0.98^{\scriptscriptstyle (0.16)}$ & $0.41^{\scriptscriptstyle (0.08)}$ & $0.52^{\scriptscriptstyle (0.08)}$ & $1.05^{\scriptscriptstyle (0.17)}$ & $1.58^{\scriptscriptstyle (0.23)}$ & $0.66^{\scriptscriptstyle (0.10)}$ & $0.83^{\scriptscriptstyle (0.14)}$ \\
RQ-VAE (Rotation) & $4.22^{\scriptscriptstyle (0.15)}$ & $6.33^{\scriptscriptstyle (0.25)}$ & $2.83^{\scriptscriptstyle (0.12)}$ & $3.51^{\scriptscriptstyle (0.17)}$ & $3.78^{\scriptscriptstyle (0.18)}$ & $5.75^{\scriptscriptstyle (0.23)}$ & $2.58^{\scriptscriptstyle (0.12)}$ & $3.22^{\scriptscriptstyle (0.13)}$ & $1.22^{\scriptscriptstyle (0.09)}$ & $2.18^{\scriptscriptstyle (0.17)}$ & $0.76^{\scriptscriptstyle (0.07)}$ & $1.07^{\scriptscriptstyle (0.10)}$ \\
RQ-VAE (SimVQ) & $4.45^{\scriptscriptstyle (0.10)}$ & $6.79^{\scriptscriptstyle (0.15)}$ & $2.98^{\scriptscriptstyle (0.08)}$ & $3.73^{\scriptscriptstyle (0.09)}$ & $4.15^{\scriptscriptstyle (0.12)}$ & $6.26^{\scriptscriptstyle (0.14)}$ & $2.83^{\scriptscriptstyle (0.06)}$ & $3.50^{\scriptscriptstyle (0.09)}$ & $2.19^{\scriptscriptstyle (0.23)}$ & $3.48^{\scriptscriptstyle (0.35)}$ & $1.41^{\scriptscriptstyle (0.12)}$ & $1.82^{\scriptscriptstyle (0.16)}$ \\
Unified (adapted) & $3.85^{\scriptscriptstyle (0.20)}$ & $5.68^{\scriptscriptstyle (0.24)}$ & $2.59^{\scriptscriptstyle (0.12)}$ & $3.18^{\scriptscriptstyle (0.14)}$ & $3.42^{\scriptscriptstyle (0.14)}$ & $5.26^{\scriptscriptstyle (0.26)}$ & $2.31^{\scriptscriptstyle (0.11)}$ & $2.89^{\scriptscriptstyle (0.12)}$ & $3.12^{\scriptscriptstyle (0.11)}$ & $4.70^{\scriptscriptstyle (0.16)}$ & $2.02^{\scriptscriptstyle (0.09)}$ & $2.53^{\scriptscriptstyle (0.10)}$ \\
\midrule
\multicolumn{13}{@{}l}{\itshape Our shared sparse semantic IDs} \\
LARS & $4.90^{\scriptscriptstyle (0.10)}$ & $7.27^{\scriptscriptstyle (0.13)}$ & $3.31^{\scriptscriptstyle (0.07)}$ & $4.07^{\scriptscriptstyle (0.08)}$ & $4.65^{\scriptscriptstyle (0.09)}$ & $6.67^{\scriptscriptstyle (0.12)}$ & $3.20^{\scriptscriptstyle (0.06)}$ & $3.87^{\scriptscriptstyle (0.07)}$ & $3.23^{\scriptscriptstyle (0.07)}$ & $4.96^{\scriptscriptstyle (0.11)}$ & $2.09^{\scriptscriptstyle (0.04)}$ & $2.62^{\scriptscriptstyle (0.05)}$ \\
\textbf{LARS--NTB} & $\mathbf{4.99}^{\scriptscriptstyle (0.09)}$ & $\mathbf{7.45}^{\scriptscriptstyle (0.08)}$ & $\mathbf{3.36}^{\scriptscriptstyle (0.06)}$ & $\mathbf{4.15}^{\scriptscriptstyle (0.05)}$ & $\mathbf{4.73}^{\scriptscriptstyle (0.09)}$ & $\mathbf{6.98}^{\scriptscriptstyle (0.07)}$ & $\mathbf{3.22}^{\scriptscriptstyle (0.06)}$ & $\mathbf{3.93}^{\scriptscriptstyle (0.04)}$ & $\mathbf{3.34}^{\scriptscriptstyle (0.07)}$ & $\mathbf{5.00}^{\scriptscriptstyle (0.10)}$ & $\mathbf{2.20}^{\scriptscriptstyle (0.05)}$ & $\mathbf{2.73}^{\scriptscriptstyle (0.06)}$ \\
\midrule
\rowcolor{larsGainBlue}
\emph{Gain vs. LARS} & +1.73\% & +2.46\% & +1.61\% & +1.98\% & +1.66\% & +4.71\% & +0.54\% & +1.53\% & +3.40\% & +0.78\% & +5.01\% & +4.31\% \\
\rowcolor{larsGainBlue}
\emph{Gain vs. best external} & +5.72\% & +4.93\% & +7.35\% & +6.68\% & +5.82\% & +4.49\% & +5.23\% & +5.08\% & +7.05\% & +6.38\% & +8.91\% & +7.91\% \\
\bottomrule
\end{tabularx}
\endgroup
\end{table*}

\begin{algorithm}[t]
\caption{Near-Tie Branch Balancing (NTB)}\label{alg:ntb}
\footnotesize
\begin{algorithmic}[1]
\Require Initial SIDs $s_i=s_i^{(0)}$, coefficients $\alpha_i^\star$, target counts $n_i$, threshold $\rho$, pass limit $P$
\Ensure Reordered SIDs $s_i'$ with fixed support and root
\State Set $w_i\gets 1+n_i$ and initialize loads for prefixes without PAD
\For{$p=1,\ldots,P$}
  \State $\mathrm{changed}\gets\mathrm{false}$
  \For{each item $i$ in deterministic order}
    \State Skip if $|S_i|\ne 3$ or $r_i<\rho$
    \State $(g,a,b)\gets s_i$
    \State $\delta\gets2w_i(W(g,b)+w_i-W(g,a))$
    \If{$\delta<0$}
      \State $s_i\gets(g,b,a)$
      \State $W(g,a)\gets W(g,a)-w_i$
      \State $W(g,b)\gets W(g,b)+w_i$
      \State $\mathrm{changed}\gets\mathrm{true}$
    \EndIf
  \EndFor
  \If{not $\mathrm{changed}$} \State \textbf{break} \EndIf
\EndFor
\State \Return $s_i'=s_i$ for all items (before suffix assignment)
\end{algorithmic}
\end{algorithm}

\subsection{Integration with Autoregressive and Parallel Generators}

Each generator uses the same mapping for histories and targets. TIGER \cite{rajput2023tiger} generates tokens sequentially and appends a suffix to distinguish items with identical SIDs. NTB changes which items share a prefix during beam search. RPG \cite{hou2025rpg} predicts the three positions in parallel and scores each candidate by summing its token log probabilities. It uses no suffix. Swapping tokens changes which atom each prediction head learns to predict. Appendix~\ref{app:ar} describes how each model retrieves candidates and distinguishes items that share an SID.

\textbf{Computational cost.} For a catalog of $N=|\mathcal I|$ items, NTB initializes the loads in $O(N)$ time and performs at most $P$ passes in $O(PN)$ time, assuming each lookup takes constant time. On Beauty, constructing SIDs from frozen embeddings takes 29.172~s, of which NTB accounts for 0.206~s (0.71\%). All encoding and ordering operations take place offline. Online recommendation uses the precomputed IDs through the generator's usual decoding procedure.

\section{Experiments}\label{sec:experiments}
We study five research questions: \textbf{RQ1}: How does LARS--NTB perform in autoregressive recommendation? \textbf{RQ2}: How well does it transfer to parallel generation? \textbf{RQ3}: What semantic properties do the SIDs exhibit? \textbf{RQ4}: How does LARS--NTB perform for long-tail items? \textbf{RQ5}: What are the contributions of atom selection and token ordering?

\subsection{Experimental Setup}\label{sec:setup}
\textbf{Datasets and metrics.} On Beauty, Toys, and MicroLens50K, we reserve each user's penultimate interaction for validation and the last for testing. With one test target per user, HR@K (TIGER) and Recall@K (RPG) both measure whether it appears in the first $K$ results. NDCG@K also rewards higher ranks ($K=5,10$). Frozen Sentence-T5-XL embeddings encode product titles, categories and brands or video titles. The main comparisons and ablations specify seeds 0--4. Appendix~\ref{app:frequency} lists the checkpoints for the frequency analysis.

\textbf{Baselines.} We compare generative recommenders and item tokenizers, including ETEGRec~\cite{liu2025etegrec}, LETTER~\cite{wang2024letter}, DIGER~\cite{fu2026diger}, R$^3$-VAE~\cite{wan2026r3vae}, RQ-KMeans, PQ-KMeans, PQ-VAE, RQ-VAE variants based on STE, Gumbel, Rotation and SimVQ \cite{oord2017vqvae,jang2017gumbel,fifty2025rotation,zhu2025simvq}, and adapted Unified. Within the shared dictionary, we compare Cosine Top-3, orthogonal matching pursuit (OMP Top-3)~\cite{tropp2007omp}, and LARS. Shared Residual selects the unused atom with the largest absolute projection onto the residual, then subtracts the signed projection. To study ordering, we hold the atoms fixed and compare NTB with random swaps and variants of NTB. LETTER is absent from the RPG comparison.

\textbf{Implementation.} Both generators use up to three semantic tokens. TIGER uses beam width 30 throughout. RPG uses parallel prediction and graph search (Appendix~\ref{app:ar}). For RPG, three codebooks of 256 entries match the 768 entries in our shared dictionary. Sharing gives each position access to more entries. We therefore isolate atom selection by comparing tokenizers with the same dictionary and token budget. Appendix~\ref{app:setup} gives the full settings.

\begin{table*}[!t]
\centering
\caption{RPG results with three semantic tokens (\%). N and R denote NDCG and Recall. Values are mean$^{(\mathrm{SD})}$ over five seeds. Bold and underlining mark first and second place. Rankings and gains use means before rounding to two decimals. Positive SDs that round to zero appear as $<0.01$.}
\label{tab:parallel}
\fontsize{7.2}{8.5}\selectfont\setlength{\tabcolsep}{1.1pt}
\begin{tabularx}{\textwidth}{@{}l*{12}{>{\centering\arraybackslash}X}@{}}
\toprule
& \multicolumn{4}{c}{Beauty} & \multicolumn{4}{c}{Toys} & \multicolumn{4}{c}{MicroLens50K} \\
\cmidrule(lr){2-5}\cmidrule(lr){6-9}\cmidrule(lr){10-13}
Method & N@5 & N@10 & R@5 & R@10 & N@5 & N@10 & R@5 & R@10 & N@5 & N@10 & R@5 & R@10 \\
\midrule
ETEGRec & $2.00^{\scriptscriptstyle (0.02)}$ & $2.42^{\scriptscriptstyle (0.03)}$ & $2.78^{\scriptscriptstyle (0.04)}$ & $4.07^{\scriptscriptstyle (0.05)}$ & $2.10^{\scriptscriptstyle (0.04)}$ & $2.61^{\scriptscriptstyle (0.03)}$ & $3.15^{\scriptscriptstyle (0.05)}$ & $4.73^{\scriptscriptstyle (0.07)}$ & $1.36^{\scriptscriptstyle (0.03)}$ & $1.66^{\scriptscriptstyle (0.04)}$ & $2.00^{\scriptscriptstyle (0.05)}$ & $2.93^{\scriptscriptstyle (0.07)}$ \\
DIGER & $1.63^{\scriptscriptstyle (0.04)}$ & $1.90^{\scriptscriptstyle (0.06)}$ & $2.15^{\scriptscriptstyle (0.06)}$ & $3.00^{\scriptscriptstyle (0.07)}$ & $1.77^{\scriptscriptstyle (0.07)}$ & $2.18^{\scriptscriptstyle (0.06)}$ & $2.58^{\scriptscriptstyle (0.08)}$ & $3.83^{\scriptscriptstyle (0.10)}$ & $1.39^{\scriptscriptstyle (0.04)}$ & $1.67^{\scriptscriptstyle (0.04)}$ & $2.01^{\scriptscriptstyle (0.05)}$ & $2.87^{\scriptscriptstyle (0.06)}$ \\
R$^3$-VAE & $1.84^{\scriptscriptstyle (0.02)}$ & $2.27^{\scriptscriptstyle (0.03)}$ & $2.71^{\scriptscriptstyle (0.03)}$ & $4.07^{\scriptscriptstyle (0.05)}$ & $2.01^{\scriptscriptstyle (0.04)}$ & $2.53^{\scriptscriptstyle (0.05)}$ & $2.99^{\scriptscriptstyle (0.05)}$ & $4.58^{\scriptscriptstyle (0.08)}$ & $1.13^{\scriptscriptstyle (0.03)}$ & $1.45^{\scriptscriptstyle (0.03)}$ & $1.62^{\scriptscriptstyle (0.04)}$ & $2.65^{\scriptscriptstyle (0.06)}$ \\
PQ-KMeans & $1.54^{\scriptscriptstyle (0.03)}$ & $1.99^{\scriptscriptstyle (0.04)}$ & $2.36^{\scriptscriptstyle (0.04)}$ & $3.73^{\scriptscriptstyle (0.05)}$ & $1.84^{\scriptscriptstyle (0.04)}$ & $2.38^{\scriptscriptstyle (0.05)}$ & $2.83^{\scriptscriptstyle (0.05)}$ & $4.50^{\scriptscriptstyle (0.09)}$ & $1.23^{\scriptscriptstyle (0.05)}$ & $1.54^{\scriptscriptstyle (0.05)}$ & $1.74^{\scriptscriptstyle (0.07)}$ & $2.72^{\scriptscriptstyle (0.09)}$ \\
RQ-KMeans & $1.81^{\scriptscriptstyle (0.05)}$ & $2.29^{\scriptscriptstyle (0.05)}$ & $2.60^{\scriptscriptstyle (0.06)}$ & $4.10^{\scriptscriptstyle (0.09)}$ & $2.14^{\scriptscriptstyle (0.04)}$ & $2.70^{\scriptscriptstyle (0.06)}$ & $3.17^{\scriptscriptstyle (0.08)}$ & $4.93^{\scriptscriptstyle (0.13)}$ & $1.33^{\scriptscriptstyle (0.05)}$ & $1.61^{\scriptscriptstyle (0.05)}$ & $1.92^{\scriptscriptstyle (0.07)}$ & $2.81^{\scriptscriptstyle (0.11)}$ \\
PQ-VAE & $2.06^{\scriptscriptstyle (0.03)}$ & $2.51^{\scriptscriptstyle (0.05)}$ & $2.91^{\scriptscriptstyle (0.05)}$ & $4.32^{\scriptscriptstyle (0.07)}$ & $\underline{2.38}^{\scriptscriptstyle (0.04)}$ & $\underline{2.89}^{\scriptscriptstyle (0.05)}$ & $\underline{3.46}^{\scriptscriptstyle (0.04)}$ & $5.02^{\scriptscriptstyle (0.09)}$ & $1.29^{\scriptscriptstyle (0.05)}$ & $1.62^{\scriptscriptstyle (0.05)}$ & $1.93^{\scriptscriptstyle (0.08)}$ & $2.93^{\scriptscriptstyle (0.09)}$ \\
RQ-VAE-STE & $2.09^{\scriptscriptstyle (0.02)}$ & $2.48^{\scriptscriptstyle (0.03)}$ & $2.96^{\scriptscriptstyle (0.03)}$ & $4.19^{\scriptscriptstyle (0.05)}$ & $2.21^{\scriptscriptstyle (0.04)}$ & $2.61^{\scriptscriptstyle (0.06)}$ & $3.15^{\scriptscriptstyle (0.06)}$ & $4.40^{\scriptscriptstyle (0.09)}$ & $1.63^{\scriptscriptstyle (0.05)}$ & $1.96^{\scriptscriptstyle (0.05)}$ & $\underline{2.37}^{\scriptscriptstyle (0.05)}$ & $3.38^{\scriptscriptstyle (0.08)}$ \\
RQ-VAE-Gumbel & $0.01^{\scriptscriptstyle (0.01)}$ & $0.02^{\scriptscriptstyle (0.02)}$ & $0.02^{\scriptscriptstyle (0.02)}$ & $0.04^{\scriptscriptstyle (0.05)}$ & $0.04^{\scriptscriptstyle (<0.01)}$ & $0.05^{\scriptscriptstyle (<0.01)}$ & $0.07^{\scriptscriptstyle (0.01)}$ & $0.09^{\scriptscriptstyle (0.01)}$ & $0.01^{\scriptscriptstyle (<0.01)}$ & $0.05^{\scriptscriptstyle (<0.01)}$ & $0.03^{\scriptscriptstyle (<0.01)}$ & $0.15^{\scriptscriptstyle (0.01)}$ \\
RQ-VAE-Rotation & $1.60^{\scriptscriptstyle (0.03)}$ & $1.95^{\scriptscriptstyle (0.05)}$ & $2.29^{\scriptscriptstyle (0.04)}$ & $3.39^{\scriptscriptstyle (0.07)}$ & $1.86^{\scriptscriptstyle (0.04)}$ & $2.24^{\scriptscriptstyle (0.05)}$ & $2.77^{\scriptscriptstyle (0.07)}$ & $3.96^{\scriptscriptstyle (0.08)}$ & $0.97^{\scriptscriptstyle (0.04)}$ & $1.11^{\scriptscriptstyle (0.05)}$ & $1.36^{\scriptscriptstyle (0.05)}$ & $1.82^{\scriptscriptstyle (0.07)}$ \\
RQ-VAE-SimVQ & $1.57^{\scriptscriptstyle (0.02)}$ & $1.81^{\scriptscriptstyle (0.02)}$ & $2.13^{\scriptscriptstyle (0.02)}$ & $2.88^{\scriptscriptstyle (0.03)}$ & $1.70^{\scriptscriptstyle (0.02)}$ & $1.98^{\scriptscriptstyle (0.03)}$ & $2.41^{\scriptscriptstyle (0.03)}$ & $3.27^{\scriptscriptstyle (0.04)}$ & $1.50^{\scriptscriptstyle (0.06)}$ & $1.76^{\scriptscriptstyle (0.08)}$ & $2.20^{\scriptscriptstyle (0.12)}$ & $3.01^{\scriptscriptstyle (0.15)}$ \\
Unified (adapted) & $1.59^{\scriptscriptstyle (0.04)}$ & $1.96^{\scriptscriptstyle (0.04)}$ & $2.26^{\scriptscriptstyle (0.06)}$ & $3.42^{\scriptscriptstyle (0.07)}$ & $1.05^{\scriptscriptstyle (0.03)}$ & $1.36^{\scriptscriptstyle (0.03)}$ & $1.61^{\scriptscriptstyle (0.03)}$ & $2.58^{\scriptscriptstyle (0.06)}$ & $1.19^{\scriptscriptstyle (0.03)}$ & $1.52^{\scriptscriptstyle (0.03)}$ & $1.81^{\scriptscriptstyle (0.03)}$ & $2.84^{\scriptscriptstyle (0.05)}$ \\
\midrule
LARS & $\underline{2.35}^{\scriptscriptstyle (0.04)}$ & $\underline{2.90}^{\scriptscriptstyle (0.05)}$ & $\underline{3.42}^{\scriptscriptstyle (0.07)}$ & $\underline{4.99}^{\scriptscriptstyle (0.09)}$ & $2.29^{\scriptscriptstyle (0.04)}$ & $2.81^{\scriptscriptstyle (0.04)}$ & $3.42^{\scriptscriptstyle (0.07)}$ & $\underline{5.05}^{\scriptscriptstyle (0.08)}$ & $\underline{1.65}^{\scriptscriptstyle (0.03)}$ & $\underline{1.98}^{\scriptscriptstyle (0.03)}$ & $2.35^{\scriptscriptstyle (0.05)}$ & $\underline{3.39}^{\scriptscriptstyle (0.06)}$ \\
LARS--NTB & $\mathbf{2.56}^{\scriptscriptstyle (0.04)}$ & $\mathbf{3.07}^{\scriptscriptstyle (0.05)}$ & $\mathbf{3.55}^{\scriptscriptstyle (0.07)}$ & $\mathbf{5.12}^{\scriptscriptstyle (0.10)}$ & $\mathbf{2.46}^{\scriptscriptstyle (0.04)}$ & $\mathbf{2.99}^{\scriptscriptstyle (0.04)}$ & $\mathbf{3.51}^{\scriptscriptstyle (0.06)}$ & $\mathbf{5.17}^{\scriptscriptstyle (0.08)}$ & $\mathbf{1.69}^{\scriptscriptstyle (0.03)}$ & $\mathbf{2.05}^{\scriptscriptstyle (0.03)}$ & $\mathbf{2.45}^{\scriptscriptstyle (0.05)}$ & $\mathbf{3.57}^{\scriptscriptstyle (0.07)}$ \\
\midrule
\rowcolor{larsGainBlue}
Gain vs. best external & +22.59\% & +22.08\% & +19.61\% & +18.53\% & +3.02\% & +3.41\% & +1.49\% & +3.08\% & +3.59\% & +4.64\% & +3.36\% & +5.68\% \\
\rowcolor{larsGainBlue}
Gain vs. LARS & +8.78\% & +5.89\% & +3.71\% & +2.65\% & +7.33\% & +6.10\% & +2.59\% & +2.45\% & +2.58\% & +3.36\% & +4.37\% & +5.31\% \\
\bottomrule
\end{tabularx}
\end{table*}

\subsection{Autoregressive Recommendation (RQ1)}\label{sec:overall}
Table~\ref{tab:main} compares SID construction methods in TIGER. \textbf{Joint sparse coding.} Before ordering optimization, LARS outperforms the strongest external baseline on 11 of 12 mean scores. These results suggest that jointly selecting atoms from a shared dictionary provides informative semantic targets under a fixed token budget.

\textbf{Ordering optimization.} NTB further improves all 12 mean scores and achieves the best mean performance across the three datasets. NDCG@10 reaches 4.15\%, 3.93\%, and 2.73\% on Beauty, Toys, and MicroLens50K, respectively. The relative gains over the strongest external baselines are 6.68\%, 5.08\%, and 7.91\%, computed from the displayed means. The consistent improvement over LARS highlights the role of token order in addition to semantic composition. Appendix~\ref{app:matched_selection} compares adaptations of recent methods.

\subsection{Parallel Recommendation (RQ2)}\label{sec:parallel_eval}
Table~\ref{tab:parallel} presents results for RPG. LARS--NTB achieves the best mean performance on all three datasets, with relative NDCG@10 gains of 22.08\%, 3.41\%, and 4.64\% over the strongest external baselines on Beauty, Toys, and MicroLens50K. LARS alone surpasses the external baselines on eight metrics. Toys illustrates why the two stages merit separate evaluation. LARS trails PQ-VAE on NDCG@10 (2.81\% versus 2.89\%). Reordering the same atoms raises the score to 2.99\%. RPG predicts all three positions directly from the history, without beam search. Swapping two atoms changes which prediction head learns each target. It can also change candidate scores during graph search. The comparison captures their combined effect.

\subsection{Semantic Representation Quality (RQ3)}\label{sec:representation_eval}
\begin{figure*}[t]
\centering
\includegraphics[width=.82\textwidth]{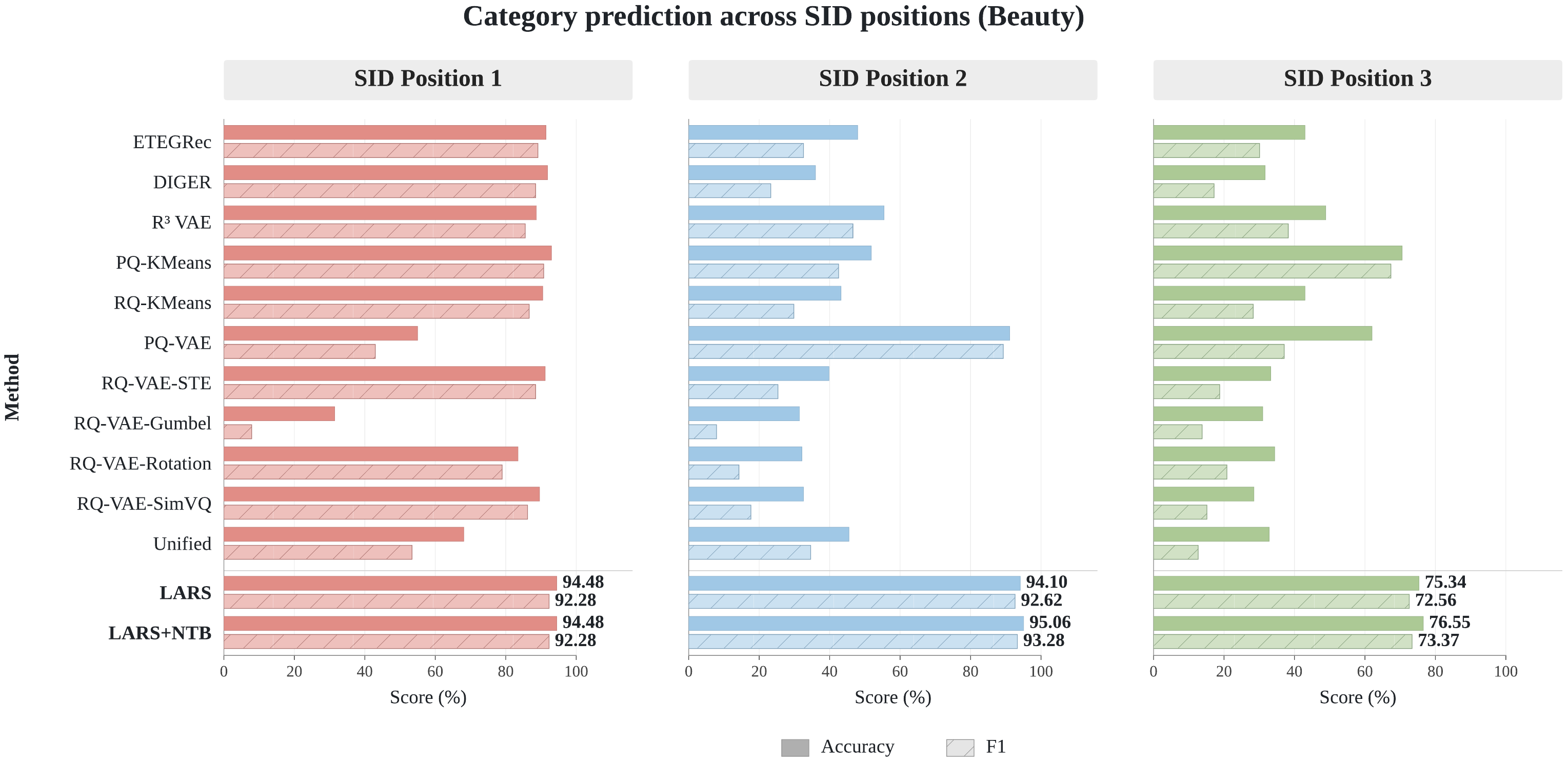}
\caption{Category prediction from individual tokens on Beauty. Accuracy and macro-F1 are shown at three positions for 13 methods. Numerical labels highlight LARS and LARS--NTB; full results appear in Table~\ref{tab:category_position}.}
\Description{Three horizontal grouped bar charts showing accuracy and F1 at SID positions 1, 2, and 3. Solid bars indicate accuracy and hatched bars indicate F1; the two proposed methods have numerical labels.}
\label{fig:semantic}
\end{figure*}

We analyze category informativeness, complementarity of functional attributes, and codebook semantic structure.
\subsubsection{Category Informativeness}
Figure~\ref{fig:semantic} compares 13 tokenizers on Beauty (Table~\ref{tab:category_position}). At each position (P1, P2, P3), we map each token to its most frequent category in the fitting set and predict categories for test items. At P2 and P3, LARS achieves 94.10\% and 75.34\% accuracy, versus 40.04\% and 33.26\% for RQ-VAE-STE. Across P1 to P3, LARS--NTB achieves accuracies of 94.48\%, 95.06\%, and 76.55\% and macro-F1 scores of 92.28\%, 93.28\%, and 73.37\%. Since embeddings include category text, this probe measures how much category information each token retains. Several tokens could encode the same category, so we examine attribute complementarity separately.

\textbf{Token reuse across positions.} A separate mapping at each position can assign different categories to the same token. We therefore learn a category mapping at P1 and apply it unchanged at P2 and P3 (Table~\ref{tab:direct_transfer}). LARS achieves accuracies of 70.93\% and 63.41\%, compared with 42.63\% and 35.03\% for Shared Residual. Both methods use the same dictionary, suggesting that atom selection affects how consistently tokens represent categories. All methods use the same data split, but excluding tokens observed fewer than three times at P1 in the fitting set can leave different test items for each method (Appendix~\ref{app:transfer}).

\begin{table}[t]
\centering
\caption{Probes of functional attributes on Beauty (\%). Cov.: coverage; Red.: effective redundancy. Top-1/2 use the same 25 attributes as Table~\ref{tab:attr_matched}. Bold: best displayed value.}
\label{tab:attributes}
\footnotesize\setlength{\tabcolsep}{3pt}
\begin{tabular*}{\columnwidth}{@{\extracolsep{\fill}}lrrrr@{}}
\toprule
& \multicolumn{2}{c}{Top-1} & \multicolumn{2}{c}{Top-2} \\
\cmidrule(lr){2-3}\cmidrule(lr){4-5}
Method & Cov. $\uparrow$ & Red. $\downarrow$ & Cov. $\uparrow$ & Red. $\downarrow$ \\
\midrule
RQ-VAE-STE & 53.70 & 35.73 & 72.52 & 45.29 \\
RQ-KMeans & 53.46 & 37.12 & 72.24 & 48.92 \\
PQ-VAE & 55.85 & 32.28 & 76.02 & 48.67 \\
PQ-KMeans (OPQ) & 54.27 & 39.16 & 72.28 & 51.99 \\
Cosine Top-3 & 54.39 & 43.53 & 75.16 & 52.42 \\
OMP Top-3 & 51.46 & 31.02 & 70.85 & 40.66 \\
\midrule
Shared Residual & 52.36 & 27.41 & 69.19 & 35.06 \\
LARS & 54.43 & 25.56 & 73.54 & \textbf{31.46} \\
LARS--NTB & \textbf{57.59} & \textbf{25.10} & \textbf{77.54} & 33.84 \\
\bottomrule
\end{tabular*}
\end{table}

\subsubsection{Semantic Redundancy and Complementarity}
We evaluate 205 Beauty items with multiple attributes using a vocabulary of 25 attributes extracted from product text. These labels describe product claims. For each token, Top-1 and Top-2 predict the one or two attributes most often associated with its index and position in the fitting set. Coverage credits each correct attribute once across the SID. Incremental coverage credits the third token only for correct attributes missed by both earlier tokens. Effective redundancy measures the fraction of correct attribute hits that repeat an attribute already counted for that item. We also report precision (Appendix~\ref{app:attributes}). Table~\ref{tab:attributes} shows that LARS reduces Top-2 redundancy to 31.46\%, compared with 45.29\% for RQ-VAE-STE. LARS--NTB achieves the highest coverage at Top-1 and Top-2 (57.59\% and 77.54\%).

At Top-1, the third token adds 3.33 percentage points of coverage for Shared Residual and 7.24 for LARS. The paired gain is 3.90 points (95\% CI: [1.46, 6.42]), compared with 2.07 points for overall coverage (95\% CI: [$-1.83$, 6.34]). The comparison with RQ-VAE-STE similarly favors LARS in the information added by the third token (Tables~\ref{tab:paired_differences} and \ref{tab:attr_matched}). A separate logistic regression probe that uses the entire SID achieves 62.93\% coverage for both LARS and RQ-VAE-STE. The confidence interval for the paired difference in Top-1 coverage includes zero. Thus, the clearest improvement is in the complementary information carried by later tokens.

When we use a single attribute mapping across positions, LARS and LARS--NTB give identical coverage, precision, and redundancy for every item. Mean coverage at Top-1 is 56.91\%. The differences in Table~\ref{tab:attributes} arise because the probe interprets each token according to its position.

\begin{table*}[t]
\centering
\caption{Codebook quality for TIGER SIDs across the catalog. Best external denotes the best value for each metric among all external methods in the appendix. LOO: Root LOO-Cos; Lift: NN20 Set Lift; $C_2$ in millions. Full results for the catalog in Table~\ref{tab:codebook_historical}.}
\label{tab:codebook}
\footnotesize\setlength{\tabcolsep}{3pt}
\begin{tabular*}{\textwidth}{@{\extracolsep{\fill}}l*{12}{c}@{}}
\toprule
& \multicolumn{4}{c}{Beauty} & \multicolumn{4}{c}{Toys} & \multicolumn{4}{c}{MicroLens50K} \\
\cmidrule(lr){2-5}\cmidrule(lr){6-9}\cmidrule(lr){10-13}
Method & LOO $\uparrow$ & Lift $\uparrow$ & $C_2$ $\downarrow$ & Util. & LOO $\uparrow$ & Lift $\uparrow$ & $C_2$ $\downarrow$ & Util. & LOO $\uparrow$ & Lift $\uparrow$ & $C_2$ $\downarrow$ & Util. \\
\midrule
Best external & 0.8470 & 51.09 & 8.38 & 100\% & 0.8507 & 49.56 & 4.93 & 100\% & 0.7097 & 29.65 & 11.01 & 100\% \\
LARS & \textbf{0.8683} & \textbf{70.97} & 7.67 & 100\% & \textbf{0.8711} & \textbf{75.43} & 3.94 & 100\% & \textbf{0.7204} & \textbf{31.17} & 8.71 & 100\% \\
LARS--NTB & \textbf{0.8683} & \textbf{70.97} & \textbf{7.27} & 100\% & \textbf{0.8711} & \textbf{75.43} & \textbf{3.67} & 100\% & \textbf{0.7204} & \textbf{31.17} & \textbf{8.07} & 100\% \\
\bottomrule
\end{tabular*}
\end{table*}

\subsubsection{Codebook Quality and Semantic Sharing}
Root LOO-Cos measures cosine similarity to the centroid of other items sharing the first token. NN20 Set Lift compares the probability of sharing a token among the 20 nearest neighbors in embedding space with that for random pairs. Utilization measures the fraction of active vocabulary entries. For Beauty, Toys, and MicroLens50K, LARS achieves Root LOO-Cos of 0.8683, 0.8711, and 0.7204 and NN20 Set Lift of 70.97, 75.43, and 31.17, respectively (Table~\ref{tab:codebook}). Both metrics exceed the best external results in the catalog comparison, indicating cohesive root groups and semantic reuse among related items. All three datasets achieve 100\% vocabulary utilization.

\subsection{Long-Tail Recommendation (RQ4)}\label{sec:tail}
\begin{figure}[b]
\centering
\includegraphics[width=.94\columnwidth]{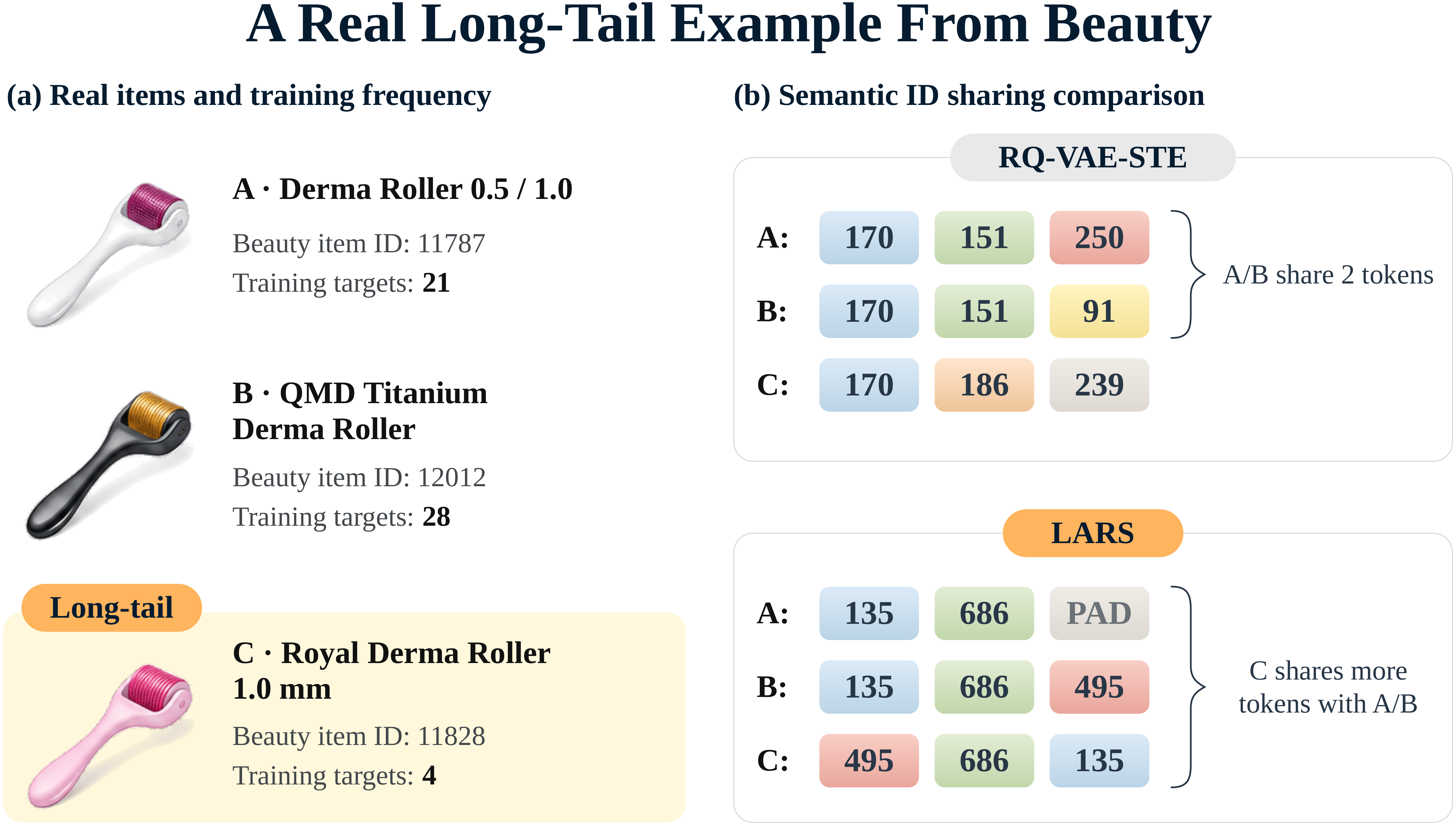}
\caption{Beauty long-tail case study. A/B have 21/28 training targets; C has four. With RQ-VAE-STE, C shares one token with each; with LARS, it shares two with A and three with B (excluding PAD).}
\Description{Three derma rollers, their training target counts, and RQ-VAE-STE and LARS identifiers showing increased semantic token overlap for the rare item.}
\label{fig:longtail}
\end{figure}
\begin{table}[!b]
\centering
\caption{Ablation across TIGER and RPG (NDCG@10, \%). Atom selection uses the same dictionary and budget; ordering keeps the atoms selected by LARS fixed. Bold marks the best score in each group. Gains compare LARS--NTB with the best other variant across both groups (excluding LARS) and with LARS. B/T/M: Beauty/Toys/MicroLens50K. Mean$^{(\mathrm{SD})}$ over five seeds. Ranks and gains use means from Tables~\ref{tab:full_tiger} and~\ref{tab:full_rpg}.}
\label{tab:joint_ablation}
\fontsize{7}{8.4}\selectfont\setlength{\tabcolsep}{2pt}
\begin{adjustbox}{max width=\columnwidth}
\begin{tabular}{@{}lrrrrrr@{}}
\toprule
& \multicolumn{3}{c}{TIGER} & \multicolumn{3}{c}{RPG} \\
\cmidrule(lr){2-4}\cmidrule(lr){5-7}
Method & B & T & M & B & T & M \\
\midrule
\multicolumn{7}{l}{\textit{Atom selection}} \\
Cosine Top-3 & $3.77^{\scriptscriptstyle (0.08)}$ & $3.62^{\scriptscriptstyle (0.06)}$ & $2.39^{\scriptscriptstyle (0.33)}$ & $1.99^{\scriptscriptstyle (0.08)}$ & $2.15^{\scriptscriptstyle (0.14)}$ & $1.39^{\scriptscriptstyle (0.06)}$ \\
OMP Top-3 & $1.65^{\scriptscriptstyle (0.91)}$ & $0.52^{\scriptscriptstyle (0.09)}$ & $1.25^{\scriptscriptstyle (0.49)}$ & $\mathbf{2.92}^{\scriptscriptstyle (0.09)}$ & $2.77^{\scriptscriptstyle (0.09)}$ & $1.81^{\scriptscriptstyle (0.04)}$ \\
LARS & $\mathbf{4.07}^{\scriptscriptstyle (0.08)}$ & $\mathbf{3.87}^{\scriptscriptstyle (0.07)}$ & $\mathbf{2.62}^{\scriptscriptstyle (0.05)}$ & $2.90^{\scriptscriptstyle (0.05)}$ & $\mathbf{2.81}^{\scriptscriptstyle (0.04)}$ & $\mathbf{1.98}^{\scriptscriptstyle (0.03)}$ \\
\midrule
\multicolumn{7}{l}{\textit{Ordering with fixed atoms}} \\
Random r1 & $3.95^{\scriptscriptstyle (0.09)}$ & $3.71^{\scriptscriptstyle (0.09)}$ & $1.60^{\scriptscriptstyle (0.76)}$ & $2.89^{\scriptscriptstyle (0.08)}$ & $2.69^{\scriptscriptstyle (0.12)}$ & $1.77^{\scriptscriptstyle (0.08)}$ \\
Random r2 & $3.97^{\scriptscriptstyle (0.13)}$ & $3.73^{\scriptscriptstyle (0.16)}$ & $2.57^{\scriptscriptstyle (0.26)}$ & $2.80^{\scriptscriptstyle (0.09)}$ & $2.65^{\scriptscriptstyle (0.13)}$ & $1.71^{\scriptscriptstyle (0.03)}$ \\
Random r3 & $3.82^{\scriptscriptstyle (0.08)}$ & $3.56^{\scriptscriptstyle (0.13)}$ & $1.97^{\scriptscriptstyle (0.51)}$ & $2.87^{\scriptscriptstyle (0.11)}$ & $2.70^{\scriptscriptstyle (0.09)}$ & $1.84^{\scriptscriptstyle (0.04)}$ \\
w/o Frequency & $3.85^{\scriptscriptstyle (0.18)}$ & $3.65^{\scriptscriptstyle (0.10)}$ & $2.01^{\scriptscriptstyle (0.59)}$ & $2.90^{\scriptscriptstyle (0.09)}$ & $2.80^{\scriptscriptstyle (0.11)}$ & $1.85^{\scriptscriptstyle (0.06)}$ \\
w/o Near-Tie & $3.97^{\scriptscriptstyle (0.11)}$ & $3.65^{\scriptscriptstyle (0.12)}$ & $2.70^{\scriptscriptstyle (0.32)}$ & $2.82^{\scriptscriptstyle (0.13)}$ & $2.81^{\scriptscriptstyle (0.14)}$ & $1.81^{\scriptscriptstyle (0.02)}$ \\
LARS--NTB & $\mathbf{4.15}^{\scriptscriptstyle (0.05)}$ & $\mathbf{3.93}^{\scriptscriptstyle (0.04)}$ & $\mathbf{2.73}^{\scriptscriptstyle (0.06)}$ & $\mathbf{3.07}^{\scriptscriptstyle (0.05)}$ & $\mathbf{2.99}^{\scriptscriptstyle (0.04)}$ & $\mathbf{2.05}^{\scriptscriptstyle (0.03)}$ \\
\midrule
\rowcolor{larsGainBlue}
Gain vs. best alt. & +4.53\% & +5.39\% & +1.10\% & +4.87\% & +6.43\% & +10.66\% \\
\rowcolor{larsGainBlue}
Gain vs. LARS & +1.98\% & +1.53\% & +4.31\% & +5.89\% & +6.10\% & +3.36\% \\
\bottomrule
\end{tabular}
\end{adjustbox}
\end{table}

Figure~\ref{fig:longtail} illustrates how a rare derma roller shares two or three atoms with more frequently observed products under LARS, even across different SID positions. Shared token parameters can enable these items to benefit from common supervision. We evaluate items appearing as targets 1--5 times within each user's last 20 training interactions. NTB uses counts from the full training histories for its separate ordering objective. Across the selected checkpoints on three datasets, LARS--NTB achieves the best NDCG@10 and HR/Recall@10 in both TIGER and RPG (Appendix~\ref{app:frequency}). On Toys, the effect of ordering is especially clear with RPG. LARS attains 2.0524\% NDCG@10, below PQ-VAE at 2.3207\%, whereas LARS--NTB reaches 2.4258\%. These results concern items seen during training. The selected checkpoints do not measure variation across runs.

\subsection{Ablation Study (RQ5)}\label{sec:ablation_eval}
Table~\ref{tab:joint_ablation} reports NDCG@10. Appendix~\ref{app:ablation} reports full metrics.

\textbf{Atom selection.} Cosine Top-3 ranks atoms independently. OMP selects them greedily and refits their coefficients after each step. LARS estimates all coefficients jointly under sparse regularization. LARS outperforms both methods on all 12 TIGER metrics. With RPG, it outperforms Cosine Top-3 on 12 metrics and OMP on nine. OMP remains competitive on Beauty. Shared Residual provides a further control by using the same dictionary without refitting earlier coefficients. On Beauty with TIGER, LARS achieves 4.07\% NDCG@10 compared with 2.24\% for Shared Residual, and LARS--NTB leads on all four metrics (Table~\ref{tab:matched_selection}).

\textbf{Token ordering.} NTB improves the original order in both backbones (Table~\ref{tab:joint_ablation}). On Beauty, its TIGER NDCG@10 reaches 4.15\%, compared with 3.95\%, 3.97\%, and 3.82\% for Random r1--r3 (Table~\ref{tab:full_tiger}). These random mappings preserve the selected atoms, roots, lengths, and PAD patterns. Each changes 545 items through eligible swaps, matching the number of changes made by NTB within each root. NTB reduces $C_2$ by 5.24\% relative to LARS and produces fewer duplicate codes (1,098 versus 1,132--1,140) and lower concentration of prefix loads than the random mappings (Table~\ref{tab:matched_random}). Matching the number of swaps within each group controls for how often the ordering changes. The remaining difference is which eligible items move. NTB uses the current loads of both branches and the weight of each candidate to make that decision. The lower $C_2$ and higher NDCG@10 on Beauty support using this information when choosing swaps.

\textbf{Frequency and swap eligibility.} With unit weights, each item contributes equally to its branch regardless of how often it appears as a target. Removing the ratio constraint permits a much weaker atom to move ahead of a stronger one. Both variants trail NTB on NDCG@10 in all six dataset and backbone combinations. Their relative performance varies. On MicroLens50K, removing frequency weighting incurs the larger drop for TIGER, while removing the ratio constraint incurs the larger drop for RPG.

Across Beauty, Toys, and MicroLens50K, $C_2$ decreases from 7.67M, 3.94M, and 8.71M to 7.27M, 3.67M, and 8.07M (Table~\ref{tab:codebook}). Root LOO-Cos, NN20 Set Lift, and utilization remain unchanged, as expected from the fixed roots and supports. A lower $C_2$ means that two targets drawn in proportion to their weights are less likely to share the same first two tokens, excluding PAD. Whether a beam retains the correct prefix also depends on the probabilities learned from each user history.

\section{Conclusion}
LARS--NTB separates atom selection from token ordering for SIDs of up to three tokens. With the dictionary fixed, joint selection improves the contribution of the third token to attribute coverage on Beauty. With the selected atoms fixed, NTB reduces prefix concentration and improves mean NDCG@10 in both generators across all three datasets. An open question is how much of the gain in parallel prediction comes from the assignment of targets to prediction heads. Evaluating the same heads with exhaustive scoring and graph retrieval would help separate this effect from changes in candidate search.

\clearpage
\abovedisplayskip=\savedabove
\belowdisplayskip=\savedbelow
\abovedisplayshortskip=\savedshortabove
\belowdisplayshortskip=\savedshortbelow
\bibliographystyle{ACM-Reference-Format}
\bibliography{references}

\appendix
\begin{center}\bfseries Appendices\end{center}
\setcounter{table}{0}
\renewcommand{\thetable}{\thesection\arabic{table}}
\renewcommand{\theHtable}{appendix.\thesection.\arabic{table}}
\renewcommand{\arraystretch}{0.92}
\setlength{\intextsep}{3pt plus 1pt minus 1pt}
\setlength{\textfloatsep}{4pt plus 1pt minus 1pt}
\setlength{\floatsep}{3pt plus 1pt minus 1pt}
\setlength{\dbltextfloatsep}{4pt plus 1pt minus 1pt}
\setlength{\dblfloatsep}{3pt plus 1pt minus 1pt}
\setlength{\abovecaptionskip}{2pt}
\setlength{\belowcaptionskip}{0pt}
\raggedbottom
\setlength{\abovedisplayskip}{5pt plus 2pt minus 1pt}
\setlength{\belowdisplayskip}{5pt plus 2pt minus 1pt}
\setlength{\abovedisplayshortskip}{2pt plus 1pt}
\setlength{\belowdisplayshortskip}{3pt plus 1pt minus 1pt}
\setcounter{figure}{0}
\renewcommand{\thefigure}{A\arabic{figure}}
\renewcommand{\theHfigure}{appendix.\arabic{figure}}
\makeatletter
\newcommand{\apppanellabel}[2]{\begingroup\protected@edef\@currentlabel{\thetable(#2)}\label{#1}\endgroup}
\makeatother
\section{Experimental Setup}\label{app:setup}
\setcounter{table}{0}
\textbf{Data.} Beauty and Toys come from Amazon Reviews 2014. All users and items have at least five interactions after filtering, applied iteratively for MicroLens50K. We reserve each user's last two interactions for validation and testing. Training histories contain up to 20 interactions, with targets starting at the second. Frozen Sentence-T5-XL \cite{ni2022sentencet5} produces embeddings of dimension 768 from product titles, categories and brands or video titles. We fit dictionaries on the filtered catalogs.
\begin{table}[!htbp]
\centering
\caption{Dataset statistics. \#Train denotes prediction examples per training epoch.}
\label{tab:A1}
\footnotesize\setlength{\tabcolsep}{3pt}
\begin{adjustbox}{max width=\columnwidth}
\begin{tabular}{@{}lrrrr@{}}
\toprule
Dataset & \#Users & \#Items & \#Interactions & \#Train \\
\midrule
Beauty & 22,363 & 12,101 & 198,502 & 116,259 \\
Toys & 19,412 & 11,924 & 167,597 & 97,267 \\
MicroLens50K & 46,420 & 14,079 & 332,730 & 186,737 \\
\bottomrule
\end{tabular}
\end{adjustbox}
\end{table}
\subsection{Tokenization and Model Configuration}\label{app:encoding}
\textbf{Encoder.} For both generators we fit $K=768$ unit atoms per dataset using 20 iterations of spherical K-means. Lasso--LARS uses float64, $\lambda=0.05$, $\varepsilon=10^{-8}$, up to 2,048 steps, an internal Karush--Kuhn--Tucker (KKT) tolerance of $10^{-5}$ and scikit-learn scaling $\alpha_{\rm sk}=\lambda/d$ without an intercept. Appendix~\ref{app:structural} compares coordinate descent (CD) \cite{friedman2010cd} and FISTA with a working set (WS-FISTA) \cite{beck2009fast}. We break ties by index and store indices $1,\ldots,K$ as $0,\ldots,K-1$ with PAD=$K$. NTB uses $\rho=0.8$ and up to 30 passes in order of item ID. We count targets from the second interaction onward in each full training sequence for $w_i=1+n_i$.

\textbf{Backbones.}\label{app:ar} TIGER uses T5 \cite{raffel2020t5} with cross entropy on three tokens and a suffix. We mask sequence padding, retain semantic PAD as a target and use beam width 30. RPG averages history token embeddings and uses three projections with bias, one per position. It averages cross entropy across positions during training. At inference it sums log probabilities, masks seen items and searches the graph for five steps with 50 neighbors. RPG omits the suffix. Three codebooks of 256 entries and one shared dictionary of 768 atoms differ in SID space and model parameterization. ETEGRec, DIGER, R$^3$-VAE, RQ-VAE and Unified supply three tokens each. PQ-VAE uses three subspaces. PQ-KMeans uses OPQ on Beauty and Toys.
\begin{table}[!htbp]
\centering
\caption{Training (B/T/M). RTX 4090, AdamW, weight decay 0.001, dropout 0.1, batch 512/96, 200 epochs; select by validation NDCG@10 every 5 epochs.}
\label{tab:A2}
\footnotesize\setlength{\tabcolsep}{2.2pt}
\begin{adjustbox}{max width=\columnwidth}
\begin{tabular}{@{}lrr@{}}
\toprule
Setting & TIGER & RPG \\
\midrule
Hidden / layers / heads & 128 / 6+6 / 4 & 448 / 2 / 4 \\
FFN / $d_{kv}$ & 256 / 64 & --- \\
Learning rate (B/T/M) & 5e-4 each & 5e-4 / 2.5e-4 / 2.5e-4 \\
Beam / candidate budget & 30 / 30 / 30 & 30 / 30 / 20 \\
Random seeds & 0--4 & 0--4 \\
\bottomrule
\end{tabular}
\end{adjustbox}
\end{table}

\textbf{RPG implementation.} The item graph retains distinct item IDs for items that share an SID. Candidate scoring includes a fixed offset $(U_i-0.5)10^{-4}$, where $U_i\sim\mathrm{Uniform}[0,1)$ is determined by the run seed; this offset can resolve near ties. Graph expansion deduplicates item IDs. For shared codes, graph construction includes an additional set overlap term with default weight 0.5. Checkpoints are selected using enumeration.

\textbf{Coefficient signs.} On frozen Beauty embeddings ($K=768$, $\lambda=0.05$), we compare $\varepsilon=0.03$ and $10^{-8}$ before/after Top-3 truncation.

\begin{table}[!t]
\centering
\caption{Negative coefficients and conflicts in coefficient signs.}
\label{tab:sign_audit}
\footnotesize\setlength{\tabcolsep}{2.4pt}\renewcommand{\arraystretch}{0.92}
\begin{adjustbox}{max width=\columnwidth}
\begin{tabular}{@{}lrr@{}}
\toprule
Measure & $\varepsilon=0.03$ & $\varepsilon=10^{-8}$ \\
\midrule
Negative / active & 0 / 47,718 & 7 / 79,180 \\
Affected / catalog & 0 / 12,101 & 4 / 12,101 \\
Top-3 non-PAD & 32,248 & 34,926 \\
Top-3 negative & 0 & 0 \\
Sign conflicts & 0 & 0 \\
\bottomrule
\end{tabular}\end{adjustbox}
\end{table}

Retained Beauty coefficients are nonnegative at both thresholds; identical sequences/supports have no sign conflicts.
\section{Theoretical Analysis}\label{app:theory}
\setcounter{table}{0}
\textbf{Joint selection.} The Lasso KKT condition is $D^\top(D\alpha^\star-\bar x)+\lambda z=0$, where $z_k\in\partial|\alpha_k^\star|$ (sign for nonzero coefficients, $[-1,1]$ otherwise). All atoms share a common residual in these conditions. Lasso--LARS and CD \cite{friedman2010cd} solve the same Lasso objective; we subsequently apply Top-$B$ truncation as a separate approximation to the problem with a limit on the number of atoms.

\textbf{Competition between two atoms.} Following \cite{tibshirani1996lasso}, fix the other atoms and let $u$ denote the remaining target. For unit atoms with $q=d_a^\top d_b\in[0,1)$, assume least squares coefficients $\beta_a^0\ge\beta_b^0\ge0$. Put $s_0=\beta_a^0+\beta_b^0$, $\delta_0=\beta_a^0-\beta_b^0$ and $h_j=d_j^\top u$. Then $h_a-h_b=(1-q)\delta_0$. For the $L_1$-constrained problem $|\beta_a|+|\beta_b|\le t$ with $0\le t\le s_0$, the solution is
\[
(\hat\beta_a,\hat\beta_b)=
\begin{cases}(t,0),&t\le\delta_0,\\
((t+\delta_0)/2,(t-\delta_0)/2),&t>\delta_0.
\end{cases}
\]
Up to a constant, the quadratic loss is $(1+q)(s-s_0)^2/4+(1-q)(\delta-\delta_0)^2/4$, with $s=\beta_a+\beta_b$, $\delta=\beta_a-\beta_b$. On $s=t$, $\delta=\min(t,\delta_0)$. Interior residual correlations equal $(1+q)(s_0-t)/2$; at $(t,0)$, $0\le h_b-qt\le h_a-t$ since their difference is $(1-q)(\delta_0-t)\ge0$. Thus the full $L_1$ KKT conditions hold. The weaker coefficient vanishes for $t\le\delta_0$. When $\delta_0=0$ and $t>0$, both coefficients are active.

\textbf{Duplicate atoms.} For $d_a=d_b$, merging coefficients $\tilde\alpha_a=\alpha_a^\star+\alpha_b^\star$, $\tilde\alpha_b=0$ leaves reconstruction unchanged and, by the triangle inequality, cannot increase the $L_1$ norm. Thus at least one optimum has at most one active duplicate; other optima may also exist \cite{zou2005elastic}. For two similar unit atoms with nonzero coefficients of the same sign at a full Lasso optimum, the merging cost is
\[
F(\tilde\alpha)-F(\alpha^\star)=(\alpha_b^\star)^2(1-d_a^\top d_b).
\]
KKT gives $r^\top(d_a-d_b)=0$, $r=\bar x-D\alpha^\star$; the penalty is unchanged. Expand $\|r-\alpha_b^\star(d_a-d_b)\|^2/2$ to obtain the identity. The cost vanishes as cosine similarity tends to one for bounded coefficients. This identity characterizes the Lasso solution before truncation and describes the cost of combining similar atoms. The tokenizer selects the top $B$ atoms without explicitly merging them.

\textbf{Permutation invariance.}\label{app:perm} Each atom and coefficient pair contributes the same summand under any permutation. By commutativity of addition, the support, weighted reconstruction, and residual norm remain unchanged. The result concerns the weighted representation used in offline encoding.

\textbf{Accounting.} We exclude items whose second token is PAD when computing $C_2$. Their prefixes stay fixed under NTB, so including these buckets would add a constant to the objective and affect its relative reductions.

\textbf{NTB descent.}\label{app:convergence} Let $p_i=(s_{i,1},s_{i,2})$ for items whose second token is not PAD. Then \[C_2=\sum_i w_i^2+2\sum_{i<j}w_iw_j\mathbf1[p_i=p_j].\] Expanding the two affected branches gives $\Delta C_2=2w(W_b+w-W_a)$. Strict descent over finitely many assignments prevents cycles. A pass with no accepted swaps is locally optimal over eligible swaps of one item at a time; the pass limit $P$ may terminate the search earlier. Roots, supports, coefficients, lengths, PAD patterns, and global counts remain fixed. Swaps can change token frequencies at positions two and three and the number of identical SIDs. If each lookup takes constant time, the cost is $O(PN)$. These properties characterize the structural objective; ranking performance is evaluated empirically.

\section{Semantic Representation Analysis}\label{app:semantic}
\setcounter{table}{0}
\setcounter{table}{2}
\begin{table*}[!tb]
\centering
\caption{Codebook quality for TIGER SIDs across datasets. L: Root LOO-Cos; S: NN20 Set Lift; C: $C_2$ ($10^6$); U: utilization (\%).}
\label{tab:codebook_historical}
\footnotesize\setlength{\tabcolsep}{2pt}
\begin{adjustbox}{max width=\textwidth}
\begin{tabular}{@{}l*{12}{r}@{}}
\toprule
& \multicolumn{4}{c}{Beauty} & \multicolumn{4}{c}{Toys} & \multicolumn{4}{c}{MicroLens50K} \\
\cmidrule(lr){2-5}\cmidrule(lr){6-9}\cmidrule(lr){10-13}
Method & L & S & C & U & L & S & C & U & L & S & C & U \\
\midrule
Unified & 0.7773 & 3.80 & 68.15 & 14.51 & 0.7738 & 3.48 & 37.26 & 14.30 & 0.6434 & 2.49 & 88.67 & 20.70 \\
MMQ & 0.7699 & 8.57 & 49.31 & 31.04 & 0.7849 & 9.91 & 28.42 & 32.55 & 0.6469 & 5.27 & 76.48 & 37.73 \\
R$^3$-VAE & 0.8035 & 14.53 & 43.13 & 69.79 & 0.8047 & 10.47 & 30.41 & 69.79 & 0.6739 & 9.38 & 40.55 & 69.48 \\
ETEGRec & 0.8272 & 28.41 & 17.26 & 81.12 & 0.8279 & 26.62 & 10.86 & 79.95 & 0.6990 & 22.57 & 12.90 & 90.23 \\
RQ-VAE-STE & 0.8291 & 34.28 & 13.55 & 80.73 & 0.8391 & 41.36 & 6.68 & 84.77 & 0.7081 & 28.91 & 11.89 & 93.28 \\
RQ-KMeans & 0.8470 & 18.97 & 12.22 & 100 & 0.8507 & 16.50 & 8.05 & 100 & 0.7097 & 24.80 & 12.02 & 94.69 \\
RQ-VAE-SimVQ & 0.8321 & 34.63 & 8.38 & 99.22 & 0.8378 & 36.48 & 4.93 & 98.83 & 0.6983 & 22.39 & 11.01 & 99.97 \\
PQ-VAE & 0.8094 & 51.09 & 13.48 & 100.00 & 0.8179 & 49.56 & 10.14 & 100.00 & 0.6811 & 28.27 & 13.28 & 100 \\
PQ-KMeans & 0.8377 & 42.78 & 18.45 & 100 & 0.8256 & 46.25 & 17.56 & 100 & 0.6918 & 29.65 & 20.13 & 100 \\
RQ-VAE-Rotation & 0.8213 & 8.02 & 30.22 & 50.78 & 0.8128 & 6.95 & 102.09 & 43.10 & 0.6960 & 8.04 & 62.81 & 68.96 \\
RQ-VAE-Gumbel & 0.7396 & 1.00 & 20596.27 & 22.66 & 0.7505 & 1.00 & 14710.05 & 33.20 & 0.6402 & 1.12 & 31259.44 & 28.18 \\
LARS & 0.8683 & 70.97 & 7.67 & 100 & 0.8711 & 75.43 & 3.94 & 100 & 0.7204 & 31.17 & 8.71 & 100 \\
LARS--NTB & 0.8683 & 70.97 & 7.27 & 100 & 0.8711 & 75.43 & 3.67 & 100 & 0.7204 & 31.17 & 8.07 & 100 \\
\bottomrule
\end{tabular}
\end{adjustbox}
\end{table*}
\setcounter{table}{0}
\subsection{Probe Protocols}\label{app:category}
\textbf{Categories.} We fit a majority category map at each position and evaluate on test items (Figure~\ref{fig:semantic}, Table~\ref{tab:category_position}). We exclude PAD and tokens seen fewer than three times during fitting. For transfer we reuse the P1 map.

\begin{table}[!htbp]
\centering
\caption{Category prediction by token position on Beauty (\%). A1--A3: Accuracy; F1--F3: macro-F1 scores by position.}
\label{tab:category_position}
\footnotesize\setlength{\tabcolsep}{1.6pt}
\begin{adjustbox}{max width=\columnwidth}
\begin{tabular}{@{}lrrrrrr@{}}
\toprule
Method & A1 & A2 & A3 & F1 & F2 & F3 \\
\midrule
ETEGRec & 91.65 & 48.2 & 43.06 & 89.2 & 32.93 & 30.08 \\
DIGER & 92.06 & 36.17 & 31.76 & 88.54 & 23.58 & 17.25 \\
R$^3$-VAE & 88.91 & 55.62 & 49.05 & 85.67 & 46.71 & 38.32 \\
PQ-KMeans & 92.98 & 52.12 & 70.55 & 90.78 & 42.78 & 67.37 \\
RQ-KMeans & 90.62 & 43.5 & 43.09 & 86.8 & 30.16 & 28.24 \\
PQ-VAE & 55.01 & 91.1 & 62.01 & 43.09 & 89.28 & 37.11 \\
RQ-VAE-STE & 91.45 & 40.04 & 33.26 & 88.63 & 25.65 & 18.9 \\
RQ-VAE-Gumbel & 31.47 & 31.77 & 31.06 & 7.98 & 8.04 & 13.82 \\
RQ-VAE-Rotation & 83.72 & 32.43 & 34.58 & 79.11 & 14.5 & 21.04 \\
RQ-VAE-SimVQ & 89.77 & 32.87 & 28.64 & 86.24 & 17.8 & 15.32 \\
Unified & 68.32 & 45.75 & 32.94 & 53.49 & 34.81 & 12.84 \\
LARS & \textbf{94.48} & 94.1 & 75.34 & \textbf{92.28} & 92.62 & 72.56 \\
LARS--NTB & \textbf{94.48} & \textbf{95.06} & \textbf{76.55} & \textbf{92.28} & \textbf{93.28} & \textbf{73.37} \\
\bottomrule
\end{tabular}
\end{adjustbox}
\end{table}

\textbf{Attributes.}\label{app:attributes} We extract attribute claims from Beauty titles and descriptions with a fixed English lexicon and regular expressions, using word boundaries and local negation filtering. The labels describe claims in product text. We group items by normalized title and split them into 8,468 fitting, 1,211 validation, and 2,422 test items (seed 20261126). Among 30 attributes, 25 meet the minimum of 12 positive fitting and two validation examples. We rank attributes by their co-occurrence with each (position, token ID) pair on 2,654 annotated fitting items. Validation selects a minimum support of one. We predict the top one or two attributes for each token on the same 205 test items with multiple attributes, excluding PAD, unseen tokens, EOS, and suffixes. For gold $A_i$, prediction $\hat A_{i,\ell}$, and $T_{i,\ell}=A_i\cap\hat A_{i,\ell}$:
\[
\begin{aligned}
\mathrm{Cov}&=|\cup_\ell T_{i,\ell}|/|A_i|,\\
\mathrm{Prec}&=|\cup_\ell T_{i,\ell}|/|\cup_\ell\hat A_{i,\ell}|,\\
\mathrm{Red}&=1-|\cup_\ell T_{i,\ell}|/\sum_\ell|T_{i,\ell}|,\\
\Delta_\ell&=|T_{i,\ell}\setminus\cup_{j<\ell}T_{i,j}|/|A_i|.
\end{aligned}
\]
We average the metrics over items. Empty predictions receive zero coverage and precision. Redundancy uses items with at least one hit, and paired redundancy uses items with hits for both methods. Paired 95\% confidence intervals use 2,000 bootstrap resamples grouped by normalized title. The full SID probe uses concatenated one-hot features and one-vs-rest logistic regression ($C=1$). A common map across positions controls for ordering.
\begin{table}[!htbp]
\centering
\caption{Beauty attribute analysis. (a) Paired Top-1 differences (LARS minus RQ-VAE-STE, pp). (b) Control with 25 attributes: Cov./Prec./Red. (\%), P3 increment (pp); Cov./Red. reproduce Table~\ref{tab:attributes}. Bold: best displayed value.}
\apppanellabel{tab:paired_differences}{a}
\apppanellabel{tab:attr_matched}{b}
\footnotesize\setlength{\tabcolsep}{2.4pt}\renewcommand{\arraystretch}{0.92}
\textbf{(a) Paired differences}\par
\begin{adjustbox}{max width=\columnwidth}
\begin{tabular}{@{}lrrr@{}}
\toprule
Metric & Difference & 95\% CI & Paired N \\
\midrule
Overall coverage & +0.73 & [-2.85, +4.63] & 205 \\
Effective redundancy & $-10.29$ & [$-13.62$, $-7.14$] & 175 \\
Third-token increment & +4.55 & [+1.95, +7.20] & 205 \\
\bottomrule
\end{tabular}
\end{adjustbox}\par\smallskip
\textbf{(b) Matched attribute control}\par
\begin{adjustbox}{max width=\columnwidth}
\begin{tabular}{@{}lrrrrr@{}}
\toprule
Method & Readout & Cov. $\uparrow$ & Prec. $\uparrow$ & Red. $\downarrow$ & P3 incr. $\uparrow$ \\
\midrule
Shared Residual & Top-1 & 52.36 & 68.70 & 27.41 & 3.33 \\
LARS & Top-1 & \textbf{54.43} & \textbf{71.71} & \textbf{25.56} & \textbf{7.24} \\
\midrule
Shared Residual & Top-2 & 69.19 & 49.72 & 35.06 & 1.87 \\
LARS & Top-2 & \textbf{73.54} & \textbf{56.83} & \textbf{31.46} & \textbf{4.23} \\
\bottomrule
\end{tabular}
\end{adjustbox}
\end{table}

\setcounter{table}{3}
\subsubsection{Category transfer across positions}\label{app:transfer}
Beauty has six category labels derived from category paths (skin care, hair care, makeup, fragrance, bath/body, tools/accessories). We shuffle 12,101 items with seed 20261119 and use 6,050 for fitting and 6,051 for evaluation. For shared vocabularies, we apply the P1 map at P2 and P3 (Table~\ref{tab:direct_transfer}). Excluding PAD and tokens observed fewer than three times at P1 during fitting can change the eligible items by method and position. Accuracy measures the fraction correct. Macro-F1 averages $2TP/(2TP+FP+FN)$ over true categories among eligible items.

\begin{table}[!t]
\centering
\caption{Direct category transfer (Accuracy / macro-F1, \%). Bold: best numerical value.}
\label{tab:direct_transfer}
\footnotesize\setlength{\tabcolsep}{2.4pt}\renewcommand{\arraystretch}{0.92}
\begin{adjustbox}{max width=\columnwidth}
\begin{tabular}{@{}lrr@{}}
\toprule
Method & P1$\to$P2 & P1$\to$P3 \\
\midrule
LARS & \textbf{70.93 / 65.23} & 63.41 / 56.20 \\
LARS--NTB & 70.42 / 64.67 & \textbf{64.05 / 56.77} \\
Shared Residual & 42.63 / 33.80 & 35.03 / 24.75 \\
Cosine Top-3 & 67.70 / 63.42 & 62.51 / 53.46 \\
OMP Top-3 & 47.20 / 37.93 & 17.44 / 11.19 \\
\bottomrule
\end{tabular}\end{adjustbox}
\end{table}

\subsubsection{Attribute controls}\label{app:attribute_extra}

LARS minus Shared Residual: Top-1 coverage +2.07 pp (95\% CI [-1.83, 6.34]); P3 increment +3.90 pp ([1.46, 6.42]).

A common map across positions yields identical scores for each item under LARS and LARS--NTB (Top-1 coverage 56.91\%).
\subsection{Codebook Diagnostics}\label{app:codebooks}
Root LOO-Cos compares each item's content embedding with the mean embedding of the other items sharing its first token. NN20 Set Lift divides the probability of sharing a token among the 20 nearest content neighbors by that for random pairs. We use global IDs for shared atoms and (position, ID) pairs for separate codebooks. Utilization is the fraction of vocabulary identities in use, excluding PAD, EOS, and suffixes. The ordered collision rate is $(N-N_{\rm unique})/N$.

\subsection{Codebook Comparison Across the Catalog}\label{app:historical_codebook}
 Table~\ref{tab:codebook_historical} compares TIGER SIDs; Table~\ref{tab:matched_random} controls Beauty ordering.

\section{Additional Experiments}\label{app:additional}
\setcounter{table}{0}
\subsection{Full Ablation}\label{app:ablation}
Random r1--r3 denote three SID mappings. The selection experiments use a common dictionary and token budget, and the ordering experiments retain support, root, and PAD. The w/o Frequency variant uses unit weights; w/o Near-Tie removes the ratio constraint.

\begin{table*}[!tb]
\centering
\caption{Full ablation (\%, mean$^{(\mathrm{SD})}$; R: HR for TIGER, Recall for RPG; N: NDCG; bold: best).}
\apppanellabel{tab:full_tiger}{a}
\apppanellabel{tab:full_rpg}{b}
\fontsize{7.2}{8.1}\selectfont\setlength{\tabcolsep}{1.0pt}\renewcommand{\arraystretch}{0.84}\setlength{\aboverulesep}{1pt}\setlength{\belowrulesep}{1.2pt}
\begin{adjustbox}{max width=\textwidth}
\begin{tabular}{@{}lrrrrrrrrrrrr@{}}
\toprule
 & \multicolumn{4}{c}{Beauty} & \multicolumn{4}{c}{Toys} & \multicolumn{4}{c}{MicroLens50K} \\
\cmidrule(lr){2-5}\cmidrule(lr){6-9}\cmidrule(lr){10-13}
Method & R@5 & R@10 & N@5 & N@10 & R@5 & R@10 & N@5 & N@10 & R@5 & R@10 & N@5 & N@10 \\
\midrule
\multicolumn{13}{@{}l}{\textbf{(a) TIGER}} \\
LARS & $4.9010^{\scriptscriptstyle (0.0996)}$ & $7.2709^{\scriptscriptstyle (0.1289)}$ & $3.3092^{\scriptscriptstyle (0.0699)}$ & $4.0726^{\scriptscriptstyle (0.0774)}$ & $4.6518^{\scriptscriptstyle (0.0916)}$ & $6.6660^{\scriptscriptstyle (0.1217)}$ & $3.2003^{\scriptscriptstyle (0.0550)}$ & $3.8692^{\scriptscriptstyle (0.0680)}$ & $3.2314^{\scriptscriptstyle (0.0712)}$ & $4.9638^{\scriptscriptstyle (0.1113)}$ & $2.0922^{\scriptscriptstyle (0.0398)}$ & $2.6177^{\scriptscriptstyle (0.0532)}$ \\
Cosine Top-3 & $4.6505^{\scriptscriptstyle (0.1236)}$ & $6.8104^{\scriptscriptstyle (0.1172)}$ & $3.0772^{\scriptscriptstyle (0.0855)}$ & $3.7689^{\scriptscriptstyle (0.0788)}$ & $4.3890^{\scriptscriptstyle (0.1149)}$ & $6.5784^{\scriptscriptstyle (0.0789)}$ & $2.9236^{\scriptscriptstyle (0.0735)}$ & $3.6211^{\scriptscriptstyle (0.0573)}$ & $2.9901^{\scriptscriptstyle (0.4641)}$ & $4.4442^{\scriptscriptstyle (0.5108)}$ & $1.9285^{\scriptscriptstyle (0.3125)}$ & $2.3942^{\scriptscriptstyle (0.3266)}$ \\
OMP Top-3 & $1.8960^{\scriptscriptstyle (1.0716)}$ & $3.2062^{\scriptscriptstyle (1.5677)}$ & $1.2255^{\scriptscriptstyle (0.7516)}$ & $1.6491^{\scriptscriptstyle (0.9099)}$ & $0.6336^{\scriptscriptstyle (0.0838)}$ & $0.8964^{\scriptscriptstyle (0.3570)}$ & $0.4373^{\scriptscriptstyle (0.0012)}$ & $0.5216^{\scriptscriptstyle (0.0898)}$ & $1.3916^{\scriptscriptstyle (0.6480)}$ & $2.5829^{\scriptscriptstyle (0.7847)}$ & $0.8663^{\scriptscriptstyle (0.4416)}$ & $1.2499^{\scriptscriptstyle (0.4856)}$ \\
Random r1 & $4.7176^{\scriptscriptstyle (0.1056)}$ & $7.1055^{\scriptscriptstyle (0.1546)}$ & $3.1769^{\scriptscriptstyle (0.0794)}$ & $3.9464^{\scriptscriptstyle (0.0885)}$ & $4.3942^{\scriptscriptstyle (0.1458)}$ & $6.7020^{\scriptscriptstyle (0.1369)}$ & $2.9720^{\scriptscriptstyle (0.1036)}$ & $3.7123^{\scriptscriptstyle (0.0873)}$ & $1.9884^{\scriptscriptstyle (0.9709)}$ & $3.1517^{\scriptscriptstyle (1.3158)}$ & $1.2300^{\scriptscriptstyle (0.6507)}$ & $1.6003^{\scriptscriptstyle (0.7628)}$ \\
Random r2 & $4.7892^{\scriptscriptstyle (0.1800)}$ & $7.1323^{\scriptscriptstyle (0.2587)}$ & $3.2194^{\scriptscriptstyle (0.1130)}$ & $3.9732^{\scriptscriptstyle (0.1314)}$ & $4.3272^{\scriptscriptstyle (0.2165)}$ & $6.6351^{\scriptscriptstyle (0.2446)}$ & $2.9891^{\scriptscriptstyle (0.1512)}$ & $3.7274^{\scriptscriptstyle (0.1601)}$ & $3.2887^{\scriptscriptstyle (0.3045)}$ & $4.8634^{\scriptscriptstyle (0.4400)}$ & $2.0227^{\scriptscriptstyle (0.2233)}$ & $2.5747^{\scriptscriptstyle (0.2640)}$ \\
Random r3 & $4.4448^{\scriptscriptstyle (0.1354)}$ & $6.8104^{\scriptscriptstyle (0.1450)}$ & $3.0544^{\scriptscriptstyle (0.0742)}$ & $3.8160^{\scriptscriptstyle (0.0755)}$ & $4.2448^{\scriptscriptstyle (0.1385)}$ & $6.1714^{\scriptscriptstyle (0.2319)}$ & $2.9436^{\scriptscriptstyle (0.1216)}$ & $3.5617^{\scriptscriptstyle (0.1330)}$ & $2.3998^{\scriptscriptstyle (0.6311)}$ & $3.8065^{\scriptscriptstyle (0.8621)}$ & $1.5214^{\scriptscriptstyle (0.4364)}$ & $1.9729^{\scriptscriptstyle (0.5096)}$ \\
w/o Frequency & $4.5387^{\scriptscriptstyle (0.2270)}$ & $6.9132^{\scriptscriptstyle (0.3429)}$ & $3.0885^{\scriptscriptstyle (0.1425)}$ & $3.8520^{\scriptscriptstyle (0.1778)}$ & $4.3169^{\scriptscriptstyle (0.1257)}$ & $6.5166^{\scriptscriptstyle (0.1800)}$ & $2.9471^{\scriptscriptstyle (0.0790)}$ & $3.6492^{\scriptscriptstyle (0.0952)}$ & $2.4795^{\scriptscriptstyle (0.7307)}$ & $3.8712^{\scriptscriptstyle (0.9832)}$ & $1.5697^{\scriptscriptstyle (0.5108)}$ & $2.0139^{\scriptscriptstyle (0.5920)}$ \\
w/o Near-Tie & $4.7981^{\scriptscriptstyle (0.1857)}$ & $7.2039^{\scriptscriptstyle (0.2151)}$ & $3.1950^{\scriptscriptstyle (0.1066)}$ & $3.9719^{\scriptscriptstyle (0.1137)}$ & $4.2963^{\scriptscriptstyle (0.1732)}$ & $6.5630^{\scriptscriptstyle (0.2467)}$ & $2.9263^{\scriptscriptstyle (0.1021)}$ & $3.6540^{\scriptscriptstyle (0.1197)}$ & $3.3197^{\scriptscriptstyle (0.3905)}$ & $5.0000^{\scriptscriptstyle (0.5223)}$ & $2.1587^{\scriptscriptstyle (0.2716)}$ & $2.7008^{\scriptscriptstyle (0.3153)}$ \\
LARS--NTB & $\mathbf{4.9859}^{\scriptscriptstyle (0.0905)}$ & $\mathbf{7.4498}^{\scriptscriptstyle (0.0779)}$ & $\mathbf{3.3625}^{\scriptscriptstyle (0.0592)}$ & $\mathbf{4.1531}^{\scriptscriptstyle (0.0499)}$ & $\mathbf{4.7290}^{\scriptscriptstyle (0.0894)}$ & $\mathbf{6.9802}^{\scriptscriptstyle (0.0735)}$ & $\mathbf{3.2177}^{\scriptscriptstyle (0.0559)}$ & $\mathbf{3.9283}^{\scriptscriptstyle (0.0441)}$ & $\mathbf{3.3412}^{\scriptscriptstyle (0.0653)}$ & $\mathbf{5.0026}^{\scriptscriptstyle (0.1017)}$ & $\mathbf{2.1970}^{\scriptscriptstyle (0.0458)}$ & $\mathbf{2.7305}^{\scriptscriptstyle (0.0572)}$ \\
\midrule
\multicolumn{13}{@{}l}{\textbf{(b) RPG}} \\
LARS & $3.4190^{\scriptscriptstyle (0.0698)}$ & $4.9877^{\scriptscriptstyle (0.0858)}$ & $2.3512^{\scriptscriptstyle (0.0426)}$ & $2.8963^{\scriptscriptstyle (0.0534)}$ & $3.4195^{\scriptscriptstyle (0.0699)}$ & $5.0484^{\scriptscriptstyle (0.0757)}$ & $2.2875^{\scriptscriptstyle (0.0429)}$ & $2.8141^{\scriptscriptstyle (0.0437)}$ & $2.3468^{\scriptscriptstyle (0.0545)}$ & $3.3895^{\scriptscriptstyle (0.0649)}$ & $1.6495^{\scriptscriptstyle (0.0316)}$ & $1.9845^{\scriptscriptstyle (0.0341)}$ \\
Cosine Top-3 & $2.4058^{\scriptscriptstyle (0.1368)}$ & $3.7920^{\scriptscriptstyle (0.2334)}$ & $1.5422^{\scriptscriptstyle (0.0612)}$ & $1.9860^{\scriptscriptstyle (0.0789)}$ & $2.7045^{\scriptscriptstyle (0.1579)}$ & $4.2963^{\scriptscriptstyle (0.2553)}$ & $1.6401^{\scriptscriptstyle (0.1090)}$ & $2.1539^{\scriptscriptstyle (0.1389)}$ & $1.6243^{\scriptscriptstyle (0.0578)}$ & $2.4451^{\scriptscriptstyle (0.1256)}$ & $1.1335^{\scriptscriptstyle (0.0422)}$ & $1.3944^{\scriptscriptstyle (0.0562)}$ \\
OMP Top-3 & $3.4110^{\scriptscriptstyle (0.1166)}$ & $4.9314^{\scriptscriptstyle (0.0947)}$ & $2.4303^{\scriptscriptstyle (0.0935)}$ & $2.9246^{\scriptscriptstyle (0.0859)}$ & $3.3824^{\scriptscriptstyle (0.0730)}$ & $4.6435^{\scriptscriptstyle (0.1309)}$ & $2.3529^{\scriptscriptstyle (0.0742)}$ & $2.7680^{\scriptscriptstyle (0.0910)}$ & $2.1745^{\scriptscriptstyle (0.0344)}$ & $3.1150^{\scriptscriptstyle (0.0537)}$ & $1.5205^{\scriptscriptstyle (0.0418)}$ & $1.8055^{\scriptscriptstyle (0.0420)}$ \\
Random r1 & $3.3269^{\scriptscriptstyle (0.0797)}$ & $4.9010^{\scriptscriptstyle (0.0969)}$ & $2.3850^{\scriptscriptstyle (0.0766)}$ & $2.8910^{\scriptscriptstyle (0.0767)}$ & $3.2145^{\scriptscriptstyle (0.1392)}$ & $4.3499^{\scriptscriptstyle (0.2547)}$ & $2.2809^{\scriptscriptstyle (0.0854)}$ & $2.6851^{\scriptscriptstyle (0.1192)}$ & $2.0918^{\scriptscriptstyle (0.0974)}$ & $3.0241^{\scriptscriptstyle (0.1563)}$ & $1.4607^{\scriptscriptstyle (0.0598)}$ & $1.7727^{\scriptscriptstyle (0.0772)}$ \\
Random r2 & $3.1856^{\scriptscriptstyle (0.1078)}$ & $4.7775^{\scriptscriptstyle (0.1216)}$ & $2.3103^{\scriptscriptstyle (0.0954)}$ & $2.7957^{\scriptscriptstyle (0.0881)}$ & $3.1517^{\scriptscriptstyle (0.1635)}$ & $4.2932^{\scriptscriptstyle (0.2029)}$ & $2.2408^{\scriptscriptstyle (0.1164)}$ & $2.6473^{\scriptscriptstyle (0.1267)}$ & $2.0685^{\scriptscriptstyle (0.0939)}$ & $2.9888^{\scriptscriptstyle (0.0719)}$ & $1.4487^{\scriptscriptstyle (0.0423)}$ & $1.7148^{\scriptscriptstyle (0.0315)}$ \\
Random r3 & $3.2590^{\scriptscriptstyle (0.0961)}$ & $4.8053^{\scriptscriptstyle (0.2206)}$ & $2.3330^{\scriptscriptstyle (0.0669)}$ & $2.8684^{\scriptscriptstyle (0.1052)}$ & $3.3247^{\scriptscriptstyle (0.0774)}$ & $4.4622^{\scriptscriptstyle (0.1555)}$ & $2.3055^{\scriptscriptstyle (0.0670)}$ & $2.6953^{\scriptscriptstyle (0.0917)}$ & $2.2430^{\scriptscriptstyle (0.0633)}$ & $3.2068^{\scriptscriptstyle (0.0608)}$ & $1.5412^{\scriptscriptstyle (0.0369)}$ & $1.8401^{\scriptscriptstyle (0.0353)}$ \\
w/o Frequency & $3.3180^{\scriptscriptstyle (0.1008)}$ & $4.9010^{\scriptscriptstyle (0.0909)}$ & $2.3883^{\scriptscriptstyle (0.0889)}$ & $2.8990^{\scriptscriptstyle (0.0853)}$ & $3.2980^{\scriptscriptstyle (0.1415)}$ & $4.5766^{\scriptscriptstyle (0.1981)}$ & $2.3494^{\scriptscriptstyle (0.0970)}$ & $2.8004^{\scriptscriptstyle (0.1115)}$ & $2.2688^{\scriptscriptstyle (0.1239)}$ & $3.1935^{\scriptscriptstyle (0.1496)}$ & $1.5568^{\scriptscriptstyle (0.0547)}$ & $1.8535^{\scriptscriptstyle (0.0630)}$ \\
w/o Near-Tie & $3.1901^{\scriptscriptstyle (0.1239)}$ & $4.9412^{\scriptscriptstyle (0.1158)}$ & $2.2424^{\scriptscriptstyle (0.1348)}$ & $2.8171^{\scriptscriptstyle (0.1312)}$ & $3.3587^{\scriptscriptstyle (0.1814)}$ & $4.6425^{\scriptscriptstyle (0.2594)}$ & $2.3510^{\scriptscriptstyle (0.1126)}$ & $2.8054^{\scriptscriptstyle (0.1357)}$ & $2.1689^{\scriptscriptstyle (0.0942)}$ & $3.0922^{\scriptscriptstyle (0.0429)}$ & $1.5065^{\scriptscriptstyle (0.0490)}$ & $1.8082^{\scriptscriptstyle (0.0249)}$ \\
LARS--NTB & $\mathbf{3.5460}^{\scriptscriptstyle (0.0675)}$ & $\mathbf{5.1201}^{\scriptscriptstyle (0.1031)}$ & $\mathbf{2.5577}^{\scriptscriptstyle (0.0381)}$ & $\mathbf{3.0669}^{\scriptscriptstyle (0.0518)}$ & $\mathbf{3.5081}^{\scriptscriptstyle (0.0594)}$ & $\mathbf{5.1721}^{\scriptscriptstyle (0.0815)}$ & $\mathbf{2.4551}^{\scriptscriptstyle (0.0381)}$ & $\mathbf{2.9859}^{\scriptscriptstyle (0.0373)}$ & $\mathbf{2.4494}^{\scriptscriptstyle (0.0477)}$ & $\mathbf{3.5696}^{\scriptscriptstyle (0.0678)}$ & $\mathbf{1.6921}^{\scriptscriptstyle (0.0269)}$ & $\mathbf{2.0511}^{\scriptscriptstyle (0.0301)}$ \\
\bottomrule
\end{tabular}
\end{adjustbox}
\end{table*}

\subsubsection{Additional comparisons}\label{app:matched_selection}
Shared Residual greedily selects unused atoms by absolute residual projection and subtracts their signed projections without refitting. AST-V2 uses training target frequencies, a quality threshold of 0.01, weighted silhouette, and MILP with a fixed budget. GeoSID-OPQ uses three subspaces of 256 entries, fits OPQ/PQ on items available during training, and performs 100 Adam shaping steps without optional PCA. Each method supplies three tokens per item to TIGER.

\begin{table}[!t]
\centering
\caption{Beauty TIGER (\%, mean$^{(\mathrm{SD})}$ over five seeds; bold: best). LARS and LARS--NTB reuse Table~\ref{tab:full_tiger}.}
\label{tab:matched_selection}
\footnotesize\setlength{\tabcolsep}{2.0pt}
\begin{adjustbox}{max width=\columnwidth}
\begin{tabular}{@{}lrrrr@{}}
\toprule
Method & HR@5 & HR@10 & N@5 & N@10 \\
\midrule
Shared Residual & $2.7635^{\scriptscriptstyle (0.8947)}$ & $4.2123^{\scriptscriptstyle (1.2236)}$ & $1.7764^{\scriptscriptstyle (0.6311)}$ & $2.2402^{\scriptscriptstyle (0.7375)}$ \\
AST-V2 adapted & $4.2570^{\scriptscriptstyle (0.1396)}$ & $6.6315^{\scriptscriptstyle (0.1513)}$ & $2.8650^{\scriptscriptstyle (0.1082)}$ & $3.6250^{\scriptscriptstyle (0.1098)}$ \\
GeoSID-OPQ adapted & $4.4940^{\scriptscriptstyle (0.0985)}$ & $7.1055^{\scriptscriptstyle (0.1199)}$ & $2.9872^{\scriptscriptstyle (0.0659)}$ & $3.8267^{\scriptscriptstyle (0.0679)}$ \\
LARS & $4.9010^{\scriptscriptstyle (0.0996)}$ & $7.2709^{\scriptscriptstyle (0.1289)}$ & $3.3092^{\scriptscriptstyle (0.0699)}$ & $4.0726^{\scriptscriptstyle (0.0774)}$ \\
LARS--NTB & $\mathbf{4.9859}^{\scriptscriptstyle (0.0905)}$ & $\mathbf{7.4498}^{\scriptscriptstyle (0.0779)}$ & $\mathbf{3.3625}^{\scriptscriptstyle (0.0592)}$ & $\mathbf{4.1531}^{\scriptscriptstyle (0.0499)}$ \\
\bottomrule
\end{tabular}\end{adjustbox}
\end{table}

\subsubsection{Controls with matched random swaps}\label{app:matched_ordering}
The three random mappings on Beauty preserve roots, supports, effective lengths, and PAD patterns. They use eligible swaps to match the number of items reordered by NTB within each root ($\rho=0.8$, 545 changed items). Table~\ref{tab:matched_random} reports structural properties, and Table~\ref{tab:full_tiger} reports the corresponding TIGER results.

\par\noindent\begin{minipage}{\columnwidth}
\centering
\captionof{table}{Structural comparison of matched random orderings on Beauty.}
\label{tab:matched_random}
\footnotesize\setlength{\tabcolsep}{2.5pt}\renewcommand{\arraystretch}{0.92}
\begin{adjustbox}{max width=\columnwidth}
\begin{tabular}{@{}lrrr@{}}
\toprule
Method & Changed items & C$_2$ & Duplicate codes \\
\midrule
LARS & 0 & 7,674,613 & 1,143 \\
LARS--NTB & 545 & 7,272,509 & 1,098 \\
Random r1 & 545 & 7,504,367 & 1,140 \\
Random r2 & 545 & 7,494,603 & 1,132 \\
Random r3 & 545 & 7,566,185 & 1,133 \\
\bottomrule
\end{tabular}\end{adjustbox}
\end{minipage}\par\vspace{2pt}

NTB reduces $C_2$ by 5.24\% relative to LARS.
\subsection{Solver Comparison and Offline Efficiency}\label{app:structural}
\textbf{Solvers.} We compare three solvers on 38,104 items using identical frozen dictionaries, normalized features, and $\lambda=0.05$. Their objectives agree numerically, and their Top-3 support, order, and NTB eligibility agree for every item (100\% pairwise agreement). Each solver satisfies a KKT residual threshold of $10^{-8}$ when checked over the full dictionary after optimization. Lasso--LARS achieves the smallest maximum residual, and WS-FISTA is fastest on all datasets. Timings include Gram matrix and input projection precomputation on a Xeon Gold 6330 with one core and one BLAS thread. Dictionary fitting, loading, one-time compilation, and NTB are excluded.
\par\noindent\begin{minipage}{\columnwidth}
\centering
\captionof{table}{Solver time for each catalog (seconds, median of three runs on one core) and maximum KKT residual.}
\label{tab:solver}
\footnotesize\setlength{\tabcolsep}{1.2pt}
\begin{adjustbox}{max width=\linewidth}
\begin{tabular}{@{}lrrrrrr@{}}
\toprule
 & \multicolumn{2}{c}{Beauty} & \multicolumn{2}{c}{Toys} & \multicolumn{2}{c}{MicroLens50K} \\
\cmidrule(lr){2-3}\cmidrule(lr){4-5}\cmidrule(lr){6-7}
Solver & Time & KKT & Time & KKT & Time & KKT \\
\midrule
Lasso--LARS & 23.00 & $2.16\times10^{-15}$ & 13.15 & $1.76\times10^{-15}$ & 17.01 & $1.83\times10^{-15}$ \\
CD & 48.03 & $2.16\times10^{-11}$ & 31.49 & $2.19\times10^{-11}$ & 38.22 & $1.62\times10^{-11}$ \\
WS-FISTA & 8.80 & $9.00\times10^{-9}$ & 7.63 & $9.00\times10^{-9}$ & 8.76 & $9.00\times10^{-9}$ \\
\bottomrule
\end{tabular}
\end{adjustbox}
\end{minipage}\par\vspace{2pt}

\textbf{Offline construction.} We time the construction of SIDs for 12,101 items from loading frozen embeddings through the assignment of disambiguation suffixes in memory. The run uses two Torch threads and two solver workers. Embedding generation, disk output, and round-trip item validation are excluded.

\par\noindent\begin{minipage}{\columnwidth}
\centering
\includegraphics[width=\columnwidth]{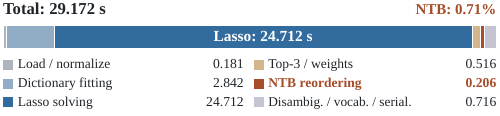}
\captionof{figure}{Beauty full offline construction, seconds (one run; stages rounded).}
\label{fig:offline_time}
\end{minipage}\par\vspace{2pt}

NTB accounts for 0.71\% of the total time (stage times are rounded). The trainable parameter counts are 3,256,704 for LARS, Shared Residual, and AST-V2; 3,256,832 for GeoSID; 3,252,352 for the ordering control; and 5,791,811 for the Beauty RPG sensitivity setting. 

\subsection{Recommendation for Infrequent Items}\label{app:frequency}
We count targets from the second interaction onward within each user's last 20 training interactions and evaluate items with 1--5 occurrences. Table~\ref{tab:freq_beauty} reports percentages for the selected TIGER (NDCG/HR@10) and RPG (NDCG/Recall@10) checkpoints, using seed 2025 for Beauty and Toys and seed 4 for MicroLens50K.
\par\noindent\begin{minipage}{\columnwidth}
\centering
\captionof{table}{Low-frequency recommendation (1--5 training targets; \%). T: TIGER; P: RPG; all metrics at 10. ML50K: MicroLens50K; RQ-STE: RQ-VAE-STE. Bold: best.}
\label{tab:freq_beauty}\label{tab:freq_toys}\label{tab:freq_microlens}
\footnotesize\setlength{\tabcolsep}{1.5pt}\renewcommand{\arraystretch}{0.92}
\begin{adjustbox}{max width=\columnwidth}
\begin{tabular}{@{}llrrrrr@{}}
\toprule
Data & Metric & RQ-STE & PQ-VAE & R$^3$-VAE & LARS & LARS--NTB \\
\midrule
\multirow{4}{*}{Beauty} & T:NDCG & 0.4385 & 0.4494 & 0.5027 & 0.5642 & \textbf{0.5743} \\
 & T:HR & 0.8177 & 1.0118 & 1.0672 & 1.2197 & \textbf{1.2335} \\
 & P:NDCG & 1.1089 & 1.3441 & 1.2526 & 1.2259 & \textbf{1.3904} \\
 & P:Recall & 2.2037 & 2.6750 & 2.5502 & 2.2176 & \textbf{2.7720} \\
\midrule
\multirow{4}{*}{Toys} & T:NDCG & 1.2733 & 1.5540 & 1.5064 & 1.5582 & \textbf{1.6947} \\
 & T:HR & 2.6565 & 3.1228 & 2.8402 & 2.9815 & \textbf{3.2924} \\
 & P:NDCG & 1.6638 & 2.3207 & 2.3049 & 2.0524 & \textbf{2.4258} \\
 & P:Recall & 3.1652 & 4.4934 & 4.3804 & 4.5641 & \textbf{4.6065} \\
\midrule
\multirow{4}{*}{ML50K} & T:NDCG & 0.0030 & 0.0000 & 0.1258 & 0.1196 & \textbf{0.2059} \\
 & T:HR & 0.0091 & 0.0000 & 0.3098 & 0.3098 & \textbf{0.4192} \\
 & P:NDCG & 0.4532 & 0.5893 & 0.4207 & 0.4803 & \textbf{0.6001} \\
 & P:Recall & 1.0570 & 1.3578 & 0.9386 & 1.1026 & \textbf{1.4671} \\
\bottomrule
\end{tabular}
\end{adjustbox}
\end{minipage}\par\vspace{2pt}

Across all 12 metrics for infrequent items, LARS--NTB ranks first.
\subsection{Parameter Sensitivity}\label{app:extra_diagnostics}
Figure~\ref{fig:sensitivity} varies one RPG parameter at a time on Beauty, starting from $(0.05,0.8)$. Reducing $\lambda$ to 0.025 improves both metrics, whereas increasing it to 0.10 lowers them. At $\lambda=0.05$, the intermediate threshold $\rho=0.8$ performs best among the three tested values, suggesting a balance between flexibility in ordering and preserving the original coefficient order.
\par\noindent\begin{minipage}{\columnwidth}
\centering
\includegraphics[width=\columnwidth]{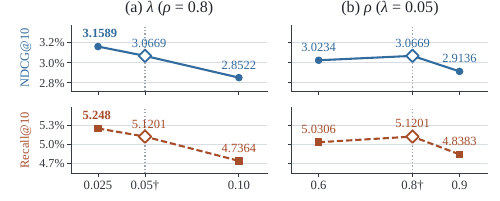}
\captionof{figure}{Beauty RPG sensitivity (\%, means over five seeds; bold: best; $^\dagger$: default).}
\label{fig:sensitivity}
\end{minipage}\par

\end{document}